\documentclass[aps,pra,reprint,superscriptaddress,nofootinbib]{revtex4-2}
\usepackage{array}[=2016-10-06]

\usepackage[T1]{fontenc}
\usepackage{amsmath,amsfonts,amssymb,amsthm}
\usepackage{mathtools}
\usepackage{bm}
\usepackage{graphicx}
\graphicspath{{./}{figures/}{figures/figures/}{overleaf_package/}{overleaf_package/figures/}}
\newcommand{\PaperFig}[1]{%
  \IfFileExists{./#1}{\includegraphics[width=3.4in]{./#1}}{%
   \IfFileExists{figures/#1}{\includegraphics[width=3.4in]{figures/#1}}{%
    \IfFileExists{figures/figures/#1}{\includegraphics[width=3.4in]{figures/figures/#1}}{%
     \IfFileExists{overleaf_package/#1}{\includegraphics[width=3.4in]{overleaf_package/#1}}{%
      \fbox{\parbox[c][1.6in][c]{0.92\linewidth}{\centering\ttfamily\small [figure \detokenize{#1} is not in this Overleaf project -- upload the PNG]}}}}}}%
}
\usepackage{booktabs}
\usepackage{multirow}
\usepackage[hidelinks]{hyperref}
\hypersetup{%
  pdftitle={Quantum Simulation of Non-Markovian Open Quantum Dynamics},
  pdfauthor={Runyu Ye, Tianyi Li, Long Xiong, Guo Yu, Xiao Yuan, Yan Zhou, and Dapeng Yu},
  pdfsubject={quant-ph},
  pdfkeywords={open quantum systems, quantum simulation, Lindblad pseudomodes, collision models}}
\usepackage{threeparttable}

\DeclareMathOperator{\Tr}{Tr}
\DeclareMathOperator{\diag}{diag}

\newcommand{\ket}[1]{|#1\rangle}
\newcommand{\bra}[1]{\langle#1|}

\newcommand{\ketbra}[2]{|#1\rangle\langle#2|}
\newcommand{\HC}{\mathcal{H}}

\newcommand{\SC}{\mathcal{S}}
\newcommand{\HCanc}{\mathcal{H}_{\mathrm{anc}}}
\newcommand{\HCM}{\mathcal{H}_{M}}
\newcommand{\HCSM}{\mathcal{H}_{S+M}}
\newcommand{\DIL}{\tilde{H}}
\newcommand{\Gen}{G}
\newcommand{\epsTrot}{\varepsilon_{\mathrm{Trotter}}}
\newcommand{\epsDLL}{\varepsilon_{\mathrm{DLL}}}
\newcommand{\epstotal}{\varepsilon_{\mathrm{total}}}
\newcommand{\epsTrunc}{\varepsilon_{\mathrm{trunc}}}
\newcommand{\ptop}{p_{\mathrm{top}}}
\newcommand{\dtrunc}{d_{\mathrm{trunc}}}

\newcommand{\Dt}{\Delta t}

\begin{document}
\onecolumngrid % front matter on a single-column page; body resumes in two-column mode later

\title{Quantum Simulation of Non-Markovian Open Quantum Dynamics}

\author{Runyu Ye}
\affiliation{School of Science and Engineering, The Chinese University of Hong Kong, Shenzhen, Shenzhen 518172, China}
\affiliation{Shenzhen International Quantum Academy, Shenzhen 518048, China}
\author{Tianyi Li}
\author{Long Xiong}
\author{Guo Yu}
\affiliation{Center on Frontiers of Computing Studies, Peking University, Beijing 100871, China}
\author{Xiao Yuan}
\email{xiaoyuan@pku.edu.cn}
\thanks{Corresponding author.}
\affiliation{Center on Frontiers of Computing Studies, Peking University, Beijing 100871, China}
\author{Yan Zhou}
\email{zhouyan@cuhk.edu.cn}
\thanks{Corresponding author.}
\affiliation{School of Science and Engineering, The Chinese University of Hong Kong, Shenzhen, Shenzhen 518172, China}
\author{Dapeng Yu}
\email{yudp@sustech.edu.cn}
\thanks{Corresponding author.}
\affiliation{Shenzhen International Quantum Academy, Shenzhen 518048, China}

%% ======================================================================
%%  ABSTRACT
%% ======================================================================
\begin{abstract}

Quantum simulation offers a promising route to study non-Markovian open quantum systems, but its practical accuracy depends on both the representation of the environment and the implementation of its dynamics on quantum hardware. Here, we develop a gate-based quantum simulation framework that combines coupled-Lindblad pseudomodes with a collision-model embedding, enabling ancilla qubits to be reset and reused at every time step without increasing the qubit overhead with simulation time. We validate the complete simulation pipeline for spin-boson models with up to six pseudomodes and establish a quantitative framework for identifying its dominant sources of error. In particular, we demonstrate that an exact representation of the bath correlation function does not guarantee an accurate qubit simulation: the finite-dimensional encoding of bosonic modes introduces an independent truncation error that can exceed the algorithmic error of the quantum circuit. Increasing the encoding from one to two qubits per mode reduces this error by several orders of magnitude, bringing it below \(10^{-4}\) in the converged regimes studied. By independently resolving the errors associated with the collision-model embedding and Trotterization, we further show that Trotter errors remain bounded in amplitude during long-time evolution, while their cumulative effect continues to grow. These results establish a quantitative accuracy framework for gate-based simulation of non-Markovian dynamics.

\end{abstract}

\maketitle

\clearpage
\twocolumngrid

%% ======================================================================
%%  1. INTRODUCTION
%% ======================================================================
\section{Introduction}

Accurate simulation of open quantum systems---where a system of interest interacts with a macroscopic environment---is a central challenge in chemical physics, with applications ranging from exciton transport in photosynthetic complexes to charge transfer in molecular electronics~\cite{breuer2002theory,weiss2012quantum}. The exponential scaling of environmental degrees of freedom renders exact classical simulation intractable beyond small model systems, motivating the development of quantum solvers---algorithmic pipelines that produce physically accurate reduced dynamics from a gate-model quantum circuit---that exploit the natural Hilbert-space structure of quantum hardware.

Two recent theoretical advances provide the building blocks for such a solver. The coupled Lindblad pseudomode theory of Huang, Park, Chan, and Lin (HPCL)~\cite{huang2026coupled} provides theoretical evidence for polylogarithmic scaling in the number of auxiliary modes required to reproduce an arbitrary bath correlation function, while guaranteeing complete positivity and trace preservation (CPTP) through a semidefinite-programming-based parameter construction. The Ding--Li--Lin (D-L-L) collision-model embedding~\cite{ding2024simulating} converts Lindblad dissipative dynamics into purely unitary evolution on an enlarged ancilla space, building on the collision-model framework~\cite{Ciccarello2022Collision} to bridge the gap between open-system master equations and the unitary gate set of quantum computers.

However, engineering these two frameworks into a practical, validated solver requires resolving three non-trivial design challenges that form an interdependent architecture: (i) \emph{hardware compatibility}---the collision model mandates ancilla reset after every step, requiring an efficient qubit-reuse strategy that preserves CPTP evolution; (ii) \emph{register layout}---the ancilla register that labels the D-L-L channels has to be organized so that the block structure of the dilated generator survives the Pauli decomposition, at a qubit cost close to the information-theoretic minimum; and (iii) \emph{classical preprocessing scalability}---the brute-force Pauli decomposition cost of $O(4^n)$ would render circuit construction intractable beyond small $N$ before the first gate is applied.

In this work we assemble these elements into a single gate-model solver and then quantify what limits its accuracy. The construction rests on three implementation elements: (i)~An \emph{ancilla-reset collision model} (Sec.~\ref{sec:ancilla-reset}) realizes the D-L-L embedding on gate-model hardware using mid-circuit qubit reset operations, keeping the ancilla qubit overhead independent of the number of time steps and enabling long-time simulations without growing the qubit count. (ii)~A \emph{subspace-separated ancilla encoding} (Sec.~\ref{sec:subspace-encoding}) lays the ancilla register out as $\HC_{\mathrm{anc}} = \HC_{\mathrm{first}} \otimes \HC_{\mathrm{second}}$ (the channel labels are embedded in, and do not fill, the two factors), so that first- and second-order channel labels are carried by disjoint qubit sets; this layout follows from the block structure of the dilated generator, and we did not carry out a controlled comparison against an unseparated layout. (iii)~An \emph{analytical $O(N^3)$ Pauli decomposition} (Sec.~\ref{sec:pauli-decomposition}) exploits the same block structure to reduce classical preprocessing from $O(4^n)$ to $O(N^3)$ for the first-order embedding.
We use multi-Lorentzian BCFs throughout, defined by exact exponential decompositions with zero fitting error for the pseudomode BCF, enabling clean isolation of algorithmic errors without BCF approximation noise. Because zero BCF-fitting error constrains only the single-excitation sector of the modes, it does not control the Fock-space truncation introduced by the qubit encoding; we therefore treat that truncation as a separate model-level error and quantify it explicitly in Sec.~\ref{sec:truncation}.

\subsection{Related Work}
\label{sec:related-work}

The present work lies at the intersection of classical methods for non-Markovian open quantum dynamics, quantum algorithms for Lindblad evolution, collision-model implementations, and resource-efficient quantum circuit design. While substantial progress has been made in these individual areas, the interplay between environmental representation, qubit encoding, and circuit-level approximations remains insufficiently understood. Here, we bridge these research directions by developing an end-to-end gate-based quantum simulation framework that integrates coupled-Lindblad pseudomodes with an ancilla-reset collision model.

\paragraph{Classical non-Markovian methods.}
Exact simulation of non-Markovian dynamics on classical hardware requires explicit representation of the bath's memory, leading to methods with steep computational scaling. Hierarchical equations of motion (HEOM)~\cite{Tanimura2020HEOM} propagate a hierarchy of auxiliary density matrices whose size grows exponentially with bath memory depth. Time-dependent density matrix renormalization group (t-DMRG)~\cite{Schollwoeck2011DMRG} methods represent the bath as a matrix product state (MPS) but bond dimensions scale unfavorably with evolution time; influence-functional tensor-network methods likewise exploit MPS representations for quantum impurity problems~\cite{thoenniss2023efficient}. Quasi-adiabatic path integral (QUAPI)~\cite{Makri1995QUAPI} methods have cost exponential in the number of time steps. The coupled Lindblad pseudomode theory~\cite{huang2026coupled,park2024quasi} achieves polynomial mode counts by encoding the bath correlation function in a compact matrix-exponential form, but the resulting Lindblad master equation still requires classical integration with $O(4^N)$ state-space dimension. Our work converts this classical bottleneck into a quantum circuit with $O(N)$ qubits. We also note that the coupled Lindblad construction describes untruncated bosonic modes, so that any qubit implementation of it must additionally truncate each mode's Fock space; as we show in Sec.~\ref{sec:truncation}, this truncation is a model approximation that the bath correlation function alone cannot certify, and we quantify it for the pseudomode regimes used here.

\paragraph{Quantum algorithms for open system dynamics.}
Cleve and Wang~\cite{CleveWang2017Lindblad} developed a quantum algorithm for Lindblad simulation using linear combination of unitaries (LCU), building on earlier sparse Markovian simulation algorithms~\cite{ChildsLi2017Quantum}. Hu et al.~\cite{hu2022general} demonstrated a general quantum algorithm for open-system dynamics based on the operator-sum and Lindblad representations. Quantum trajectory (Monte Carlo wavefunction) methods~\cite{Dalibard1992QTraj,Molmer1993QTraj} require many repetitions to sample over stochastic trajectories, with shot count scaling as $O(1/\varepsilon^2)$. Our D-L-L-based approach differs in that it converts the dissipative dynamics into purely unitary evolution on an enlarged space, enabling direct Trotterization without trajectory sampling.

\paragraph{Collision models on quantum hardware.}
The collision-model framework~\cite{Ciccarello2022Collision,Lorenzo2017Stroboscopic,Giovannetti2012Repeated} provides a natural bridge between open-system master equations and the unitary gate set of quantum computers, and collision-model dynamics have already been run on superconducting hardware: Cattaneo et al.~\cite{Cattaneo2023Dissipative} simulated dissipative collective effects with a multipartite collision model on IBM devices, characterizing gate errors and verifying the result by process tomography. The D-L-L embedding~\cite{ding2024simulating} formalized this connection for Lindblad dynamics, establishing rigorous truncation error bounds and demonstrating the $\sqrt{\Dt}$ scaling for correct dissipation rates. Independently, Christensen et al.~\cite{Christensen2026ancilla} proposed an ancilla-train approach based on the convolution square root of the bath correlation function, which shares the ancilla-allocation concept but differs in the mathematical framework. What this work adds to that line is not a new embedding but a quantitative accounting of its errors: we separate the Trotter discretization from the D-L-L truncation, and we quantify the Fock-space truncation that the qubit encoding itself introduces. 

\paragraph{Ancilla management in quantum simulation.}
Ancilla qubit management is a recurring challenge in quantum algorithms. Mid-circuit measurement and reset~\cite{DeCross2023} enable qubit reuse and are increasingly available on contemporary quantum hardware platforms. Our ancilla-reset collision model directly leverages this capability, implementing the D-L-L framework with an ancilla overhead that is independent of the number of time steps, which is essential for long-time simulations at fixed qubit count.

\paragraph{Positioning of this work.}

This work bridges the gap between theoretical pseudomode representations of non-Markovian environments and their practical realization on gate-based quantum computers. By integrating the coupled-Lindblad pseudomode formalism (HPCL) with the D-L-L collision-model embedding, we establish an end-to-end quantum simulation framework featuring reusable ancilla registers, structure-preserving ancilla encoding, and polynomial-cost analytical Pauli decomposition for the first-order embedding. Beyond this algorithmic construction, a central contribution of our work is to establish a systematic error characterization that distinguishes the physical approximation introduced by finite-dimensional bosonic encoding from the algorithmic approximations associated with collision-model embedding and Trotterization. We demonstrate that an exact representation of the bath correlation function is insufficient to guarantee accurate reduced system dynamics under qubit encoding, and identify regimes in which Fock-space truncation dominates the simulation error. Furthermore, we reveal distinct long-time behaviors of the maximum and cumulative Trotter errors, providing insights into accuracy control beyond conventional instantaneous error metrics. The framework is validated through a three-way comparison of Trotterized quantum circuits, exact-dilated evolution, and classical Lindblad dynamics for \(N \le 6\) pseudomodes, with classical scaling analysis extended to \(N=8\) (Table~\ref{tab:n-scaling}). Together, these contributions provide a quantitative foundation for balancing qubit resources, circuit complexity, and simulation accuracy in non-Markovian quantum dynamics. The numerical validation focuses on diagonal (decoupled) \(H\) and \(\Gamma\) instances of the coupled-Lindblad framework, while the extension to non-diagonal configurations and the associated Pauli decomposition cost are discussed in Sec.~\ref{sec:limitations}.

%% ======================================================================
%%  2. THEORY
%% ======================================================================
\section{Theory}
\label{sec:theory}

\subsection{Coupled Lindblad Pseudomode Formalism}
\label{sec:clp-formalism}

We consider the standard spin-boson model:
\begin{equation}
\hat{H} = \hat{H}_S + \hat{H}_B + \hat{H}_{SB},
\label{eq:spin-boson}
\end{equation}
where $\hat{H}_S$ is the system Hamiltonian (taken here as $\hat{H}_S = \frac{\omega_e}{2}\hat{\sigma}_z$ with $\omega_e=1.0$; we adopt the computational-basis convention $\hat{\sigma}_z=\diag(1,-1)$ and dimensionless units with $\hbar=1$, all frequencies and couplings being quoted in units of $\omega_e$), $\hat{H}_B = \int_0^\infty \omega \,\hat{b}_\omega^\dagger \hat{b}_\omega \, d\omega$ is the bosonic bath, and $\hat{H}_{SB} = \hat{S}\hat{B}$ describes the system-bath coupling with $\hat{B} = \int_0^\infty \sqrt{J(\omega)}(\hat{b}_\omega + \hat{b}_\omega^\dagger) \, d\omega$. Throughout we take the coupling operator $\hat{S}=\hat{\sigma}_x$ and the system initial state $\ket{1}_S$ (so $\langle\hat{\sigma}_z(0)\rangle=-1$ in this convention). We consider a Gaussian bath at zero temperature, so that the environment is fully characterized by its vacuum two-time correlation function and the pseudomode initial state is the vacuum.

The central object encoding the environmental influence is the bath correlation function (BCF):
\begin{align}
C(t) &= \Tr\!\big(\hat{B}(t)\hat{B}(0)\hat{\rho}_B(0)\big), \\
\hat{B}(t) &= e^{i\hat{H}_B t} \hat{B} e^{-i\hat{H}_B t}.\notag
\end{align}

For a Gaussian bath at zero temperature, the BCF uniquely determines the reduced system dynamics $\hat{\rho}_S(t)$ for fixed $\hat{H}_S$, $\hat{S}$, and $\hat{\rho}_S(0)$~\cite{tamascelli2018nonperturbative}. Consequently, under these assumptions any auxiliary construction whose BCF matches $C(t)$ on $[0, T]$ exactly reproduces the true reduced dynamics up to time $T$.

The coupled Lindblad pseudomode theory~\cite{huang2026coupled} constructs such an auxiliary representation using $N$ pseudomodes with annihilation operators $\{\hat{b}_k\}_{k=1}^N$. The system-plus-pseudomode density operator $\hat{\rho}_{SA}^c(t)$ obeys the CPTP Lindblad master equation:
\begin{align}
\frac{d}{dt}\hat{\rho}_{SA}^c = -i[\hat{H}_S + \hat{H}_A + \hat{H}_{SA}, \hat{\rho}_{SA}^c] + \boldsymbol{D}_A(\hat{\rho}_{SA}^c),
\label{eq:lindblad}
\end{align}
with the pseudomode Hamiltonian, system-pseudomode coupling, and Lindblad dissipator:
\begin{align}
\hat{H}_A &= \sum_{k,l=1}^N H_{kl} \,\hat{b}_k^\dagger \hat{b}_l, \quad H = H^\dagger, \label{eq:HA} \\
\hat{H}_{SA} &= \hat{S}\hat{A}, \quad \hat{A} = \sum_{k=1}^N \bigl(g_k \hat{b}_k^\dagger + \overline{g_k} \hat{b}_k\bigr), \label{eq:HSA} \\
\boldsymbol{D}_A(\bullet) &= \sum_{k,l=1}^N \Gamma_{kl}\!\left(2\hat{b}_l \bullet \hat{b}_k^\dagger - \{\hat{b}_k^\dagger\hat{b}_l, \bullet\}\right), \quad \Gamma \succeq 0, \label{eq:DA}
\end{align}
with the initial pseudomode vacuum $\hat{\rho}_A(0) = |\boldsymbol{0}\rangle\langle\boldsymbol{0}|$.\footnote{In the HPCL formalism we use the subscript $A$ for the pseudomode auxiliary environment (equivalent to $M$ elsewhere); this should not be confused with the D-L-L collision ancilla (denoted $\mathrm{anc}$ in Sec.~\ref{sec:dll-embedding}).} The conditions $H = H^\dagger$ and $\Gamma \succeq 0$ guarantee CPTP dynamics. The key distinction from earlier pseudomode constructions is that both $H$ and $\Gamma$ may be dense matrices: off-diagonal elements mediate couplings between pseudomodes, providing $\mathcal{O}(N^2)$ tunable parameters---versus $\mathcal{O}(N)$ for decoupled schemes---enabling the $\mathrm{polylog}(T/\varepsilon)$ mode-number scaling established in HPCL~\cite{huang2026coupled}.

\paragraph{Boson Fock-space truncation.}
Equations~\eqref{eq:HA}--\eqref{eq:DA} are written for genuine bosonic modes with an infinite-dimensional Fock space. Two features of the construction make the truncation of that space an approximation that has to be controlled explicitly rather than absorbed into the formalism. First, Eq.~\eqref{eq:HSA} contains both $\hat{b}_k^\dagger$ and $\hat{b}_k$, so $\hat{H}_{SA}$ does \emph{not} conserve the pseudomode excitation number $\sum_k \hat{b}_k^\dagger \hat{b}_k$: the coupling can create excitations out of the vacuum, and the occupations are not bounded by the initial (vacuum) state. Second, the exactness premise above is a statement about the BCF alone. The BCF of Eq.~\eqref{eq:bcf-matrix} is determined entirely by the single-excitation sector $\hat{b}^\dagger(t)\hat{b}(0)$, which is identical for every local truncation dimension $\dtrunc \ge 2$; matching $C(t)$ therefore places no constraint on the multi-excitation sector, and the truncation error is invisible to it. We make this explicit in Sec.~\ref{sec:truncation}: the truncation is a controlled model approximation whose size is set by the population of the highest retained level, and it is quantified independently of the algorithmic errors.
\begin{equation}
C^c(t) = g^\dagger e^{-iKt} g, \quad K = H - i\Gamma,
\label{eq:bcf-matrix}
\end{equation}
where $g \in \mathbb{C}^N$ is the coupling vector and $K$ is the generator matrix; this form holds for the vacuum pseudomode state, for which only the $\hat{b}^\dagger(t)\hat{b}(0)$ sector of the Hermitian coupling contributes. Eq.~\eqref{eq:bcf-matrix} is the central mathematical object: the BCF is determined entirely by the spectral structure of the $N \times N$ complex matrix $K$.

\subsubsection{Gauge Transformation and SDP Parameter Construction}
\label{sec:gauge-sdp}

The parameter triplet $(g, H, \Gamma)$ is obtained from a quasi-Lindblad pseudomode representation~\cite{park2024quasi} whose BCF,
\begin{equation}
C^q(t) = l^\dagger e^{-i\Lambda t} r, \quad \Lambda = \diag(\omega_k - i\gamma_k),
\end{equation}
achieves optimal mode-number scaling but violates CP (the complex weights $\overline{l_k} r_k$ are the source of the violation). HPCL~\cite{huang2026coupled} establishes a gauge transformation converting the quasi-Lindblad form to a CPTP coupled Lindblad form while exactly preserving the BCF:
\begin{equation}
\Lambda \to K = X\Lambda X^{-1}, \quad l^\dagger \to l^\dagger X^{-1}, \quad r \to X r,
\end{equation}
governed by the feasibility condition
\begin{equation}
\exists\, Y \succ 0 \text{ s.t. } Yr = l,\quad i(Y\Lambda - \Lambda^\dagger Y) \succeq 0,
\end{equation}
where $Y = X^\dagger X$. This condition is solved via semidefinite programming (SDP):
\begin{equation}
\min_{Y \succ 0} \|l - Yr\|_2^2 \quad \text{s.t.} \quad i(Y\Lambda - \Lambda^\dagger Y) \succeq 0,
\label{eq:sdp}
\end{equation}
a convex optimization problem---a critical improvement over the non-convex optimization used in earlier constructions~\cite{mascherpa2020optimized,lednev2024lindblad}. For the multi-Lorentzian BCFs used throughout this work the triplet $(g,H,\Gamma)$ is realized in closed form by Eq.~\eqref{eq:bcf-lorentzian} with diagonal $H$ and $\Gamma$, so Eq.~\eqref{eq:sdp} is not exercised numerically here; it is the general route for correlation functions that must first be fitted, and it sets the exactness standard---a vanishing residual $\|l-Yr\|_2$---against which any such fitted construction is gauged. When the residual vanishes, the gauge transformation is exact and the recovered parameters are
\begin{equation}
\begin{aligned}
X = \sqrt{Y}, \quad g = Xr, \quad K = X\Lambda X^{-1},\\
H = \frac{K + K^\dagger}{2}, \quad \Gamma = \frac{K^\dagger - K}{2i}.
\end{aligned}
\end{equation}

\subsubsection{Computational Basis for Quantum Implementation}
\label{sec:comp-basis}

For quantum circuit implementation, we work in the basis where $\Gamma$ is diagonal, obtained via the spectral decomposition $\Gamma = V^\dagger \diag(\gamma_1, \dots, \gamma_N) V$. Applying the same unitary consistently, $H \to V H V^\dagger$, $g \to V g$, and $b_k \to \tilde b_k = \sum_l V_{kl} b_l$, the Lindblad dissipator takes the diagonal form
\begin{equation}
\boldsymbol{D}_A(\bullet) = \sum_{j=1}^N \gamma_j\!\left(2\tilde{b}_j \bullet \tilde{b}_j^\dagger - \{\tilde{b}_j^\dagger \tilde{b}_j, \bullet\}\right),
\end{equation}
with rotated jump operators $\tilde{b}_j$. This diagonalization is a computational convenience: it replaces a dense $N \times N$ Lindblad dissipator with $O(N)$ independent diagonal channels, dramatically simplifying the Pauli decomposition and ancilla assignment. The transformation is a global unitary rotation of the pseudomode operators that exactly preserves the BCF and the reduced system dynamics on $[0, T]$.

The unitary rotation applies to any Hermitian $\Gamma$; the numerical validation of this work uses diagonal $\Gamma$ (multi-Lorentzian BCFs). In the non-diagonal case the same construction produces cross-mode coherent hopping terms $\tilde{b}_j^\dagger \tilde{b}_k$ in $H$ and a larger Pauli term count (see Sec.~\ref{sec:limitations}).

\subsubsection{Lorentzian Spectral Density}
\label{sec:spectral-density-types}

Throughout this work, we employ multi-Lorentzian bath correlation functions of the form
\begin{equation}
C_{\mathrm{L}}(t) = \sum_{k=1}^{N} g_k^2 e^{-i\omega_k t - \gamma_k |t|},
\label{eq:bcf-lorentzian}
\end{equation}
which are realized exactly by the pseudomode construction with $H=\diag(\omega_1,\dots,\omega_N)$, $\Gamma=\diag(\gamma_1,\dots,\gamma_N)$, and coupling vector $g=(g_1,\dots,g_N)^\top$; Eq.~\eqref{eq:bcf-matrix} then gives $C^c(t)=\sum_k g_k^2 e^{-(i\omega_k+\gamma_k)t}$ for $t\ge0$. The associated spectral density on the full real-frequency axis is
\begin{equation}
J_{\mathrm{L}}(\omega) = \frac{1}{\pi}\sum_{k=1}^{N} \frac{g_k^2 \gamma_k}{(\omega - \omega_k)^2 + \gamma_k^2},
\qquad \omega\in\mathbb{R},
\label{eq:j-lorentzian}
\end{equation}
so that $C_{\mathrm{L}}(t)=\int_{-\infty}^{\infty} J_{\mathrm{L}}(\omega)e^{-i\omega t}\,d\omega$ exactly. Eq.~\eqref{eq:spin-boson} defines a positive-frequency bath, whose vacuum correlation function is the one-sided integral $\int_0^\infty J(\omega)e^{-i\omega t}d\omega$, whereas the pseudomode family used here is specified by the two-sided kernel of Eq.~\eqref{eq:bcf-lorentzian}. The two differ by the negative-frequency weight $\sum_k g_k^2\bigl(\tfrac12-\arctan(\omega_k/\gamma_k)/\pi\bigr)$, which is $8.3\%$, $6.5\%$ and $5.5\%$ of $C_{\mathrm{L}}(0)$ at $N=1,2,3$. We therefore take $C_{\mathrm{L}}(t)$ itself as the definition of the bath model: the vanishing fitting error reported below refers to the exact exponential decomposition of this kernel, not to a fit of an independently specified positive-frequency spectral density. Within the simulation window used here the negative-frequency piece is a few-percent correction---writing $D\equiv C_{\mathrm{L}}(t)-\int_0^\infty J_{\mathrm{L}}(\omega)e^{-i\omega t}d\omega$, $|D|/|C_{\mathrm{L}}|$ is $3.4$--$8.3\%$ for $t\le2$---and because $D(t)\to iJ_{\mathrm{L}}(0)/t$ it is \emph{not} negligible at long times, reaching $5.8$--$28\%$ of $|C_{\mathrm{L}}|$ at $t=10$. A strictly positive-frequency reading of Eq.~\eqref{eq:j-lorentzian} would require a different pseudomode decomposition rather than a change of normalization: the one-sided kernel contains logarithmic ${E}_1$ terms and is not a finite sum of damped exponentials, so rescaling the coupling weight $\sum_k g_k^2$ to match $C_{\mathrm{L}}(0)$ (by $+9.0\%$, $+7.0\%$ and $+5.8\%$ at $N=1,2,3$, i.e.\ $+4.4\%$, $+3.4\%$ and $+2.9\%$ in each $g_k$) would change the entire dynamics instead of correcting the convention. Eq.~\eqref{eq:bcf-lorentzian} should thus be read as an effective model whose bath operator has support at $\omega<0$, which would make $\hat{H}_B$ unbounded below, rather than as the microscopic Hamiltonian of a physical environment. In all numerical experiments we use $\omega_e=1.0$, $\omega_k = 1.5 + 0.7(k-1)$, $\gamma_k = 0.8/(k+1)$, and $g_k^2 = 1/[2(k+1)]$ for $k=1,\dots,N$. This cleanly isolates Trotter and D-L-L truncation errors from any BCF approximation noise, making Lorentzian BCFs the ideal platform for algorithmic error analysis. All numerical results in Sec.~\ref{sec:results} are obtained from these Lorentzian BCFs; the extension to non-exponential spectral densities (e.g., Ohmic) is discussed in Sec.~\ref{sec:limitations}.

%% ----------------------------------------------------------------------
\subsection{Ding--Li--Lin Collision Model Embedding}
\label{sec:dll-embedding}

While Section~\ref{sec:clp-formalism} provides a CPTP Lindblad master equation, gate-model quantum computers implement only unitary evolution. The D-L-L collision model\cite{ding2024simulating} converts Lindblad dynamics into unitary evolution on an enlarged Hilbert space through the introduction of ancilla degrees of freedom.

\textbf{Truncation orders.} We define the truncation order $m$ through the dilated generator $\Gen^{(m)} = \sqrt{\Dt}\,\DIL$, obtained by expanding the D-L-L collision dynamics in powers of $\sqrt{\Dt}$ and retaining terms through order $m$ in the associated $\Dt$-error expansion. We denote the implemented channel sets by $S_1$ (first-order) and $S_2^{\rm partial}$ (the partial second-order set used in this work). The $S_1$ expansion retains the first-order jump channels $L_k$; it is a first-order D-L-L scheme with single-step error $\mathcal{O}(\Dt^{2})$ [Eq.~\eqref{eq:dll-evolution}] and worst-case cumulative bound $\mathcal{O}(T\cdot\Dt)$ [Eq.~\eqref{eq:dll-bound} with $m=1$]. The $S_2^{\rm partial}$ expansion adds the first-order block corrections and the product channels $\propto L_j L_k$. The full D-L-L second-order construction additionally contains the diagonal-block $\mathcal{O}(\Dt^2)$ anticommutator correction, the commutator channels, and the triple-product channels; because our implementation retains only the channels listed in the block table of Sec.~\ref{sec:second-order}, the rigorous second-order cumulative bound $\mathcal{O}(T\cdot\Dt^{2})$ applies only to the full construction, and the empirical convergence of our truncated channel set $S_2^{\rm partial}$ is analyzed in Sec.~\ref{sec:error-analysis}.

\subsubsection{Dilated Hamiltonian Construction}
\label{sec:dilated-hamiltonian}

For a Lindblad equation with jump operators $\{L_j\}_{j=1}^J$ (rates absorbed into the jump operators),
\begin{equation}
\frac{d\rho}{dt} = -i[H_{\mathrm{tot}}, \rho] + \sum_{j=1}^J \left(L_j \rho L_j^\dagger - \frac{1}{2}\{L_j^\dagger L_j, \rho\}\right),
\label{eq:lindblad-standard}
\end{equation}%
the D-L-L embedding constructs the dilated Hamiltonian on $\HCSM \otimes \HCanc$:
\begin{equation}
\DIL = \sqrt{\Dt}\,H_{\mathrm{tot}} \otimes I_{\mathrm{anc}} + \sum_{j=1}^J
\bigl(L_j \otimes \ket{j}\bra{0}_{\mathrm{anc}} + L_j^\dagger \otimes \ket{0}\bra{j}_{\mathrm{anc}}\bigr),
\label{eq:dll-hamiltonian}
\end{equation}%
Here the $\sqrt{\Dt}$ prefactor on $H_{\mathrm{tot}}$ ensures that the coherent block of $\Gen^{(1)}=\sqrt{\Dt}\,\DIL$ enters at $\mathcal{O}(\Dt)$, while the jump blocks enter at $\mathcal{O}(\sqrt{\Dt})$; after squaring, this yields the correct $\mathcal{O}(\Dt)$ dissipative step.

\begin{equation}
\begin{split}
\rho_{S+M}(t + \Dt) = \Tr_{\mathrm{anc}}\!\bigl[
&e^{-i\sqrt{\Dt}\,\DIL} (\rho_{S+M}(t) \otimes \ket{0}\bra{0}_{\mathrm{anc}})\\
&\times e^{i\sqrt{\Dt}\,\DIL} \bigr] + \mathcal{O}(\Dt^{2}),
\end{split}
\label{eq:dll-evolution}
\end{equation}

The $\sqrt{\Dt}$ scaling of the evolution time, combined with the jump-block structure of Eq.~\eqref{eq:dll-hamiltonian}, yields the correct $\mathcal{O}(\Dt)$ dissipation. Three properties of this construction are essential: (i) the ancilla is traced out rather than post-selected, so the success probability is identically 1---no post-selection on ancilla measurement outcomes is required; (ii) each jump operator corresponds to a collision between the system-plus-modes and ancilla state $\ket{j}_{\mathrm{anc}}$; (iii) the ancilla dimension is $|\SC_{\mathrm{anc}}| = J + 1$.

\subsubsection{Mapping to Coupled Lindblad Parameters}
\label{sec:clp-mapping}

In our implementation, the D-L-L jump operators are derived from the diagonalized $\Gamma$ basis. Let $\gamma_j$ be the eigenvalues of $\Gamma$ and $\tilde{b}_j = \sum_{k=1}^N V_{jk} b_k$ the rotated mode operators; the HPCL dissipator of Eq.~\eqref{eq:DA} then reads $\sum_j \gamma_j (2\tilde{b}_j \bullet \tilde{b}_j^\dagger - \{\tilde{b}_j^\dagger \tilde{b}_j,\bullet\})$, which equals the standard Lindblad form of Eq.~\eqref{eq:lindblad-standard} with jump operators
\begin{equation}
L_j = \sqrt{2\gamma_j}\,\tilde{b}_j, \quad j = 1,\dots,N.
\end{equation}
\paragraph{Truncated bosons and the hardcore limit.}
A qubit implementation requires a finite local dimension per mode, so we replace $\hat{b}_k$ by the $\dtrunc$-level truncation
\begin{equation}
b^{(\dtrunc)}\ket{n} = \sqrt{n}\,\ket{n-1}, \quad n = 0, 1, \dots, \dtrunc-1 ,
\label{eq:truncated-boson}
\end{equation}
which is the exact bosonic lowering operator on that basis but satisfies the canonical commutator only up to a defect at the top level,
\begin{equation}
\bigl[b^{(\dtrunc)}, b^{(\dtrunc)\dagger}\bigr] = 1 - \dtrunc\,\ketbra{\dtrunc-1}{\dtrunc-1} .
\label{eq:truncation-defect}
\end{equation}
The smallest choice $\dtrunc = 2$ is the hardcore-boson representation of Ref.~\cite{Somma2002}, $b^{(2)} \to \sigma_k^- = (X_k + iY_k)/2$, for which Eq.~\eqref{eq:truncation-defect} reduces to the nilpotency $(\sigma_k^+)^2 = 0$. This nilpotency is the essential difference from a real boson: $(\hat{b}^\dagger)^n$ keeps exciting for every $n$, whereas a hardcore mode supports at most one excitation. The distinction matters here precisely because $\hat{H}_{SA}$ of Eq.~\eqref{eq:HSA} does not conserve excitation number, so the multi-excitation sector is populated along the evolution and cannot be discarded. The natural small parameter is therefore not the mean occupation but the population of the \emph{highest retained level},
\begin{equation}
\ptop = \max_{t \le T}\, \max_{k} \bra{\dtrunc-1}\hat{\rho}_A^{(k)}(t)\ket{\dtrunc-1},
\label{eq:ptop}
\end{equation}
since Eq.~\eqref{eq:truncation-defect} is a statement about $\ket{\dtrunc-1}$ alone. For $\dtrunc = 2$ the two coincide, $\ptop = \max_k\langle \hat{b}_k^\dagger \hat{b}_k\rangle$, which is why the hardcore case looks deceptively benign whenever the occupation is small; for $\dtrunc > 2$ they differ, and it is $\ptop$ that must be small. With this mapping the rotated jump operators are $c_k = \sum_{l=1}^N V_{kl} \sigma_l^-$, so that $L_k = \sqrt{2\gamma_k}\,c_k$ in the hardcore case. (For the diagonal-$\Gamma$ Lorentzian case $V$ is a real permutation, so $c_k$ as defined above coincides with its conjugate; the form used here is the one consistent with $\Gamma=V^\dagger\diag(\gamma)V$ and $\tilde b=Vb$.) The total Hamiltonian is $H_{\mathrm{tot}} = H_S + H_A + H_{SA}$ where $H_S = \frac{\omega_e}{2}\sigma_z$.

Substituting into Eq.~\eqref{eq:dll-hamiltonian} and multiplying by $\sqrt{\Dt}$ yields the first-order dilated generator in block-matrix form:
\begin{equation}
\setlength{\arraycolsep}{4pt}
\Gen^{(1)} = \sqrt{\Dt}\,\DIL =
\begin{pmatrix}
\Dt H_{\mathrm{tot}} & \sqrt{2\Dt}\,\mathbf{c}^{\dagger} \\[3pt]
\sqrt{2\Dt}\,\mathbf{c} & \mathbf{0}
\end{pmatrix},
\label{eq:gen-first-order}
\end{equation}
where $\mathbf{c} = (\sqrt{\gamma_1}c_1, \dots, \sqrt{\gamma_N}c_N)^\top$ collects the $N$ jump channels and $\mathbf{0}$ is the $N\times N$ zero block.

The ancilla space has dimension $N+1$ (states $\ket{0}, \ket{1}, \dots, \ket{N}$), requiring $a = \lceil \log_2(N+1) \rceil$ ancilla qubits.

\subsubsection{Partial Second-Order Channel Set (\texorpdfstring{$S_2^{\mathrm{partial}}$}{S2 partial})}
\label{sec:second-order}

For $m=2$, the implemented D-L-L expansion includes the first-order channels plus product channels $\propto L_j L_k$ labeled by \emph{ordered} pairs $(j,k)\in\{1,\dots,N\}^2$, expanding the ancilla state space to $|\SC_{\mathrm{anc}}| = 1 + N + N^2$. The block assignments, using $c_k$, are:

\begin{center}
{\footnotesize\setlength{\tabcolsep}{3pt}%
\begin{tabular}{@{}lll@{}}
\toprule
Block & Formula & Physical role \\
\midrule
$(0,0)$ & $\Dt H_{\mathrm{tot}}$ & Coherent system-mode evolution \\
$(k,0)$ & $\sqrt{2\gamma_k \Dt}\, c_k + \mathcal{O}(\Dt^{3/2})$ & First-order jump coupling \\
$(jk,0)$ & $\sqrt{2}\,\Dt\,\sqrt{\gamma_j\gamma_k}\, c_j c_k$ & Second-order coupling \\
\bottomrule
\end{tabular}}
\end{center}

The $\mathcal{O}(\Dt^{3/2})$ correction in the $(k,0)$ block is the D-L-L first-level correction. In our implementation it reads
\begin{equation}
\begin{aligned}
\mathrm{corr}_k &= -i H_{\mathrm{tot}} L_k - \frac{1}{6} L_k C_{\mathrm{sum}} - \frac{1}{2} C_{\mathrm{sum}} L_k,\\
C_{\mathrm{sum}} &= \sum_{j=1}^N L_j^\dagger L_j,
\end{aligned}
\label{eq:corr-k}
\end{equation}
and the generator block is $\sqrt{\Dt}\,[\sqrt{2\gamma_k}c_k + (\Dt/2)\,\mathrm{corr}_k]$.

Here $L_k=\sqrt{2\gamma_k}c_k$ is the same jump operator that appears in the leading term of the $(k,0)$ block, so $\mathrm{corr}_k$ describes that operator dressed by $H_{\mathrm{tot}}$ and by the total damping $C_{\mathrm{sum}}$.

\textbf{Derivation of the block prefactors.}
The non-diagonal block coefficient $\sqrt{2\gamma_k\Dt}$ in Eq.~\eqref{eq:gen-first-order} follows from two substitutions. First, the HPCL dissipator of Eq.~\eqref{eq:DA} is written in the $2$-form $2\tilde b_l \bullet \tilde b_k^\dagger - \{\tilde b_k^\dagger \tilde b_l,\bullet\}$; in the diagonal-$\Gamma$ basis it therefore corresponds to the standard Lindblad form of Eq.~\eqref{eq:lindblad-standard} with jump operators $L_k = \sqrt{2\gamma_k}\,\tilde b_k$, i.e.\ the factor $\sqrt{2\gamma_k}$ belongs to the jump operator itself. Second, the D-L-L dilated Hamiltonian (Eq.~\eqref{eq:dll-hamiltonian}) carries the jump operators in its off-diagonal blocks and is evolved for time $\sqrt{\Dt}$, so the generator block is $\sqrt{\Dt}\,L_k = \sqrt{2\gamma_k\Dt}\,\tilde b_k$. (The factor $1/2$ appearing in the Pauli decomposition of the ancilla projectors, $\ket{k}\bra{0} = \frac{1}{2}(X_k - iY_k)$, is a decomposition coefficient of the projector and does not enter the physical block coefficient $\sqrt{2\gamma_k\Dt}$.) Likewise, the product-channel coefficient $\sqrt{2}\,\Dt\sqrt{\gamma_j\gamma_k}$ in the block table follows from the D-L-L product block $\sqrt{\Dt/2}\,L_j L_k$ in $\DIL$: multiplying by $\sqrt{\Dt}$ gives $\frac{\sqrt{2}}{2}\Dt\, L_jL_k$, and substituting $L_k=\sqrt{2\gamma_k}\,c_k$ yields $\sqrt{2}\,\Dt\sqrt{\gamma_j\gamma_k}\,c_jc_k$.

\subsubsection{Ancilla Qubit Encoding}
\label{sec:ancilla-encoding}

The ancilla Hilbert space is encoded on $a = \lceil \log_2|\SC_{\mathrm{anc}}| \rceil$ qubits in the compact encoding, before the sub-register layout of Sec.~\ref{sec:subspace-encoding} is applied. The key encoding parameters for $N = 1, 2, 3$ are:

\begin{center}
\begin{tabular}{ccccc}
\toprule
Order & $|\SC_{\mathrm{anc}}|$ & $a$ ($N{=}1$) & $a$ ($N{=}2$) & $a$ ($N{=}3$) \\
\midrule
$m=1$ & $N+1$ & 1 & 2 & 2 \\
$m=2$ & $1+N+N^2$ & 2 & 3 & 4 \\
\bottomrule
\end{tabular}
\end{center}

The subspace-separated encoding of Sec.~\ref{sec:subspace-encoding} uses $a_{\mathrm{total}}=a_{\mathrm{first}}+a_{\mathrm{second}}$ instead (Table~\ref{tab:encoding-cost}).

A subtle observation is that when the ancilla qubit count $a$ changes between $m=1$ and $m=2$, the Pauli decomposition of physically identical ancilla projectors (e.g., $\ket{1}\bra{0}$) acquires different qubit support---single-qubit $X, Y$ terms for $a=1$ versus two-qubit $ZX, ZY$ terms for $a=2$. This changes which terms of the generator are available to accumulate Trotter error, and it is the reason the layout of Sec.~\ref{sec:subspace-encoding} fixes the support of the first-order channel labels; we stress that we did not run a controlled comparison of Trotter error between layouts, so this is a structural statement about the decomposition and not a measured error reduction.

\subsubsection{Pauli Decomposition Requirement}
\label{sec:pauli-requirement}

To implement the time evolution operator $e^{-i\Gen^{(m)}}$ on a gate-model quantum computer via Trotter decomposition, the generator must be expressed as a sum of Pauli strings:
\begin{equation}
\Gen^{(m)} = \sum_i c_i P_i, \quad c_i \in \mathbb{R}, \quad P_i \in \{I, X, Y, Z\}^{\otimes n}.
\end{equation}

A brute-force approach---enumerating all $4^n$ Pauli strings and computing $\Tr[P_i \Gen^{(m)}] / 2^n$ for each---has prohibitive $O(4^n)$ cost. An analytical solution exploiting the block structure of $\Gen^{(m)}$ is presented in Section~\ref{sec:pauli-decomposition}.

%% ======================================================================
%%  3. METHODS: QUANTUM CIRCUIT IMPLEMENTATION
%% ======================================================================
\section{Methods: Quantum Circuit Implementation}
\label{sec:methods}

To realize the objects of Section~\ref{sec:theory}---a CPTP Lindblad master equation with pseudomode parameters $(g, H, \Gamma)$ and a D-L-L dilated generator $\Gen^{(m)}$---as a gate-model quantum circuit, the construction uses three implementation elements. The ancilla-reset collision model (Sec.~\ref{sec:ancilla-reset}) directly implements the D-L-L framework; the subspace-separated encoding (Sec.~\ref{sec:subspace-encoding}) fixes the qubit support of the first-order channel labels across truncation orders; and the analytical Pauli decomposition (Sec.~\ref{sec:pauli-decomposition}) reduces classical preprocessing cost.

\subsection{Ancilla-Reset Collision Model}
\label{sec:ancilla-reset}

In the D-L-L collision model, each time step evolves the system-plus-modes-plus-ancilla state forward under the dilated Hamiltonian $\DIL$, after which the ancilla is traced out to recover the reduced system-plus-modes state. On gate-model hardware, this process translates to: (i) initialize ancilla qubits in $\ket{0}_{\mathrm{anc}}$, (ii) apply $e^{-i\sqrt{\Dt}\,\DIL}=e^{-i\Gen^{(m)}}$ via Trotter decomposition, (iii) reset ancilla qubits to $\ket{0}_{\mathrm{anc}}$ via mid-circuit reset operations, (iv) repeat for the next time step.

\subsubsection{Mid-Circuit Reset Implementation}

Mid-circuit qubit reset~\cite{DeCross2023} is an increasingly available operation on contemporary quantum hardware platforms (IBM, Quantinuum, IonQ). It non-unitarily projects the qubit to $\ket{0}$ and discards any prior state information. In the collision-model context, provided the reset outcome is not used to classically control later operations, the reduced system-plus-mode state after reset-and-discard is identical to the state obtained by tracing out the ancilla subspace.

The total qubit count for the ancilla-reset collision model is
\begin{equation}
Q_{\mathrm{reset}} = \underbrace{1}_{\text{system}} + \underbrace{N}_{\text{modes}} + a_{\mathrm{total}},
\end{equation}
where $a_{\mathrm{total}} = a_{\mathrm{first}} + a_{\mathrm{second}}$ is the total ancilla qubit count per step (see Sec.~\ref{sec:subspace-encoding}; for $m=1$, $a_{\mathrm{total}} = \lceil\log_2(N+1)\rceil$), and the term $N$ counts one qubit per pseudomode, i.e.\ the hardcore ($\dtrunc=2$) encoding of Eq.~\eqref{eq:truncated-boson}; a $\dtrunc$-level mode would contribute $\lceil\log_2\dtrunc\rceil$ qubits instead (Sec.~\ref{sec:truncation}). Crucially, $Q_{\mathrm{reset}}$ is \emph{independent of the number of time steps $n_{\mathrm{steps}}$}: the same ancilla qubits are reused across all steps via reset operations, in contrast with a fresh-ancilla collision model whose ancilla count would grow linearly with $T/\Dt$.

\subsubsection{CPTP Guarantee}

The ancilla-reset protocol guarantees complete positivity and trace preservation at every step. After step $j$, the system-plus-modes state is:
\begin{equation}
\rho_{S+M}(t_j) = \Tr_{\mathrm{anc}}\!\bigl[ U_j \, (\rho_{S+M}(t_{j-1}) \otimes \ket{0}\bra{0}_{\mathrm{anc}}) \, U_j^\dagger \bigr],
\end{equation}
where $U_j = e^{-i\Gen^{(m)}}$ is the (Trotter-decomposed) unitary evolution on the enlarged space. The ancilla reset at the end of step $j$ discards the ancilla's state, equivalent to tracing it out. Because the ancilla is initialized in a pure state $\ket{0}\bra{0}_{\mathrm{anc}}$ at the start of each step, each Trotter factor is unitary and the map $\Phi_j: \rho_{S+M} \mapsto \Tr_{\mathrm{anc}}[U_j(\rho_{S+M} \otimes \ket{0}\bra{0}_{\mathrm{anc}})U_j^\dagger]$ is a CPTP map by construction (Stinespring dilation). This per-step CPTP property holds exactly; the map remains an approximation to the target Lindblad dynamics whose accuracy is governed by $\Dt$ and the truncation order $m$.

\subsection{Trotter Evolution and Error Characterization}
\label{sec:trotter}

The time evolution under $\Gen^{(m)}$ is implemented via Trotter decomposition using Strang splitting:
\begin{equation}
U(\Dt) = \prod_{j=M}^{1} e^{-i\theta_j P_j/2} \cdot \prod_{j=1}^{M} e^{-i\theta_j P_j/2},
\end{equation}
where $P_j$ are the Pauli strings from the decomposition of $\Gen^{(m)}$ and $\theta_j \in \mathbb{R}$ are the corresponding coefficients (the generator is Hermitian). As a practical heuristic diagnostic, we use the pairwise weighted commutator sum
\begin{equation}
\mathcal{S} \equiv \sum_{p<q} |\theta_p \theta_q| \cdot \|[P_p, P_q]\|,
\label{eq:trotter-proxy}
\end{equation}
as a qualitative non-commutativity indicator. This proxy is not a rigorous Trotter error bound: the leading Strang-splitting error is a nested double commutator $\propto [[\cdot,\cdot],\cdot]$ with cubic factors of $\theta$, whereas $\mathcal{S}$ involves only pairwise commutators and quadratic factors of $\theta$. It also ignores phase cancellation and uses $\|[P_p,P_q]\|=2$ for anticommuting Pauli strings. The quantitative Trotter error values reported in Table~\ref{tab:error-decomposition} (obtained via the exact-dilated separation method) provide the numerical comparison. We emphasize that $\mathcal{S}$ is used only as a comparative non-commutativity diagnostic; because the $\theta_j$ themselves carry $\Dt$-dependent powers, $\mathcal{S}$ does not predict the measured $\Dt$-scaling of $\epsTrot$ (which is $\Dt^{p}$ with $p=1.02$--$1.20$ on the common window of Fig.~\ref{fig:dll-convergence}; see Sec.~\ref{sec:error-analysis}).

The Pauli decomposition of $\Gen^{(m)}$, and hence the commutator sum $\mathcal{S}$, is fixed by the way the D-L-L ancilla levels are mapped onto qubits: a different assignment of levels to basis states changes both the number of Pauli strings and their weight. The layout used in this work is described next.

%% ----------------------------------------------------------------------
\subsection{Subspace-Separated Ancilla Encoding}
\label{sec:subspace-encoding}

\subsubsection{Where the layout enters}
\label{sec:encoding-ambiguity}

A fundamental design choice arises when mapping the D-L-L collision-model ancilla states onto qubits. For $m=1$ with $N=1$, the ancilla space has dimension $|\SC_{\mathrm{anc}}| = N+1 = 2$, requiring $a = 1$ qubit. For $m=2$ with $N=1$, the state space expands to $1+N+N^2 = 3$ ancilla states, requiring $a = 2$ qubits despite the first-order coupling involving only the same two physical states as in the $m=1$ case.

The qubit count changes the Pauli decomposition of the channel projectors. For $a=1$, the ancilla projector $\ket{1}\bra{0}$ decomposes as $\frac{1}{2}X - \frac{i}{2}Y$---two single-qubit Pauli terms. For $a=2$, the same physical projector $\ket{01}\bra{00}$ decomposes as $\frac{1}{4}IX + \frac{1}{4}ZX - \frac{i}{4}IY - \frac{i}{4}ZY$---four two-qubit Pauli terms. The Frobenius norm of each projector is preserved (Parseval's theorem), but the \emph{qubit support} changes: the $a=2$ encoding uses two-qubit strings ($ZX$, $ZY$) where $a=1$ uses only single-qubit terms. The layout below gives the first-order channel labels a sub-register of their own, so that their support is fixed by the number of first-order levels alone and does not grow with the truncation order $m$.

\subsubsection{The layout used in this work}
\label{sec:necessity-subspace}

Giving the first-order level labels their own sub-register means that the first-order channel projectors are built from Pauli strings confined to $a_{\mathrm{first}}$ qubits, independently of how many second-order channels are retained. The price is a wider register: at $N=2,3$ the layout costs $+2$ ancilla qubits relative to the most compact mapping of the same level set (and nothing at $N=1$); asymptotically the overhead is $a_{\mathrm{first}}+a_{\mathrm{second}}-a_{\mathrm{compact}}=\lceil\log_2(N+1)\rceil+\lceil\log_2(N^2+1)\rceil-\lceil\log_2(1+N+N^2)\rceil \approx \log_2 N$. We did not run a controlled comparison of Trotter error between layouts, so the support argument above is a statement about the Pauli decomposition and not a measured error reduction.

\subsubsection{Tensor Product Decomposition}
\label{sec:tensor-decomposition}

We decompose the ancilla space as a tensor product:
\begin{equation}
\HC_{\mathrm{anc}} = \HC_{\mathrm{first}} \otimes \HC_{\mathrm{second}},
\end{equation}
with subspace dimensions:
\begin{align}
\HC_{\mathrm{first}}&: \dim = 2^{a_{\mathrm{first}}}, \quad
a_{\mathrm{first}} = \lceil \log_2(N+1) \rceil, \\
\HC_{\mathrm{second}}&: \dim = 2^{a_{\mathrm{second}}}, \quad
a_{\mathrm{second}} = \lceil \log_2(N^2+1) \rceil, \\
a_{\mathrm{total}} &= a_{\mathrm{first}} + a_{\mathrm{second}}.\notag
\end{align}

In $\HC_{\mathrm{first}}$, the ancilla states $\ket{0}, \ket{1}, \dots, \ket{N}$ are encoded using exactly $a_{\mathrm{first}}$ qubits, so the first-order channel projectors have the same qubit support they would have in the $m=1$ encoding. In the tensor product representation, the block structure of $\Gen^{(2)}$ becomes:
\begin{align}
\ket{0}_{\mathrm{total}} &= \ket{0}_{\mathrm{first}} \otimes \ket{0}_{\mathrm{second}}, \notag \\
\Gen_{k0}&: c_k \otimes \ket{k}\bra{0}_{\mathrm{first}} \otimes \ket{0}\bra{0}_{\mathrm{second}}, \notag \\
\Gen_{0k}&: c_k^\dagger \otimes \ket{0}\bra{k}_{\mathrm{first}} \otimes \ket{0}\bra{0}_{\mathrm{second}}, \notag \\
\Gen_{(jk)0}&: c_j c_k \otimes \ket{0}\bra{0}_{\mathrm{first}} \otimes \ket{(j,k)}\bra{0}_{\mathrm{second}}, \notag \\
\Gen_{0(jk)}&: c_k^\dagger c_j^\dagger \otimes \ket{0}\bra{0}_{\mathrm{first}} \otimes \ket{0}\bra{(j,k)}_{\mathrm{second}}.
\end{align}

The first-order coupling blocks ($\Gen_{k0}, \Gen_{0k}$) are gated by the second-subspace vacuum projector $\ket{0}\bra{0}_{\mathrm{second}}$, while the second-order blocks ($\Gen_{(jk)0}, \Gen_{0(jk)}$) are gated by $\ket{0}\bra{0}_{\mathrm{first}}$. The vacuum projectors decompose into identity $I$ and diagonal $Z$ Pauli terms; both are retained exactly in the generator, and no approximate Pauli consolidation is used in the implemented circuit. In particular, the second-order block uses $\ket{0}\bra{0}_{\mathrm{first}}$ rather than $I_{\mathrm{first}}$: this is the faithful D-L-L encoding, because it keeps the second-order product state $\ket{0}_{\mathrm{first}}\otimes\ket{(j,k)}_{\mathrm{second}}$ orthogonal to the first-order state $\ket{k}_{\mathrm{first}}\otimes\ket{0}_{\mathrm{second}}$ and makes the product channel enter only from the joint vacuum.

The qubit cost of this encoding is given in Table~\ref{tab:encoding-cost}.

\begin{table}[htbp]
\caption{Subspace-separated ancilla qubit cost for $m=2$, relative to the most compact encoding of the same level set, $a_{\mathrm{compact}}=\lceil\log_2(1+N+N^2)\rceil$.}
\label{tab:encoding-cost}
\begin{center}
\begin{tabular}{cccccc}
\toprule
$N$ & $a_{\mathrm{first}}$ & $a_{\mathrm{second}}$ & $a_{\mathrm{total}}$ & Compact $a$ & Overhead \\
\midrule
1 & 1 & 1 & 2 & 2 & 0 \\
2 & 2 & 3 & 5 & 3 & +2 \\
3 & 2 & 4 & 6 & 4 & +2 \\
\bottomrule
\end{tabular}
\end{center}
\end{table}

For $N=1$, the qubit count is unchanged; at $N=2,3$, the layout incurs a $+2$-qubit overhead, and in general the overhead is $a_{\mathrm{first}}+a_{\mathrm{second}}-a_{\mathrm{compact}}=\lceil\log_2(N+1)\rceil+\lceil\log_2(N^2+1)\rceil-\lceil\log_2(1+N+N^2)\rceil\approx\log_2 N$. Within this layout the first-order channel projectors occupy a fixed set of qubits whenever the first-order level set is unchanged; the second-order blocks are gated by orthogonal ancilla states in the second sub-register.

%% ----------------------------------------------------------------------
\subsection{Analytical \texorpdfstring{$O(N^3)$}{O(N³)} Pauli Decomposition}
\label{sec:pauli-decomposition}

The dilated generator $\Gen^{(m)}$ exhibits a highly structured block form (Eq.~\eqref{eq:gen-first-order} and its $m=2$ generalization). We exploit this structure to avoid the $O(4^n)$ cost of brute-force Pauli enumeration; related tree-based Pauli decomposition methods have been developed for generic sparse matrices~\cite{Koska2024PTDR}. The decomposition proceeds in four steps:

\begin{enumerate}
\item \textbf{Decompose $H_{\mathrm{tot}}$} into a Pauli sum. Since the pseudomode coupling terms are sparse (at most $O(N^2)$ non-zero coefficients), this step requires $O(N^2)$ operations and produces $O(N^2)$ terms.

\item \textbf{Decompose each jump operator $L_k$} into its Pauli sum $\sum_i \ell_{k,i} P_i^{\mathrm{(sys+mode)}}$. Each $L_k$ is a linear combination of at most $N$ mode operators, each contributing $O(1)$ Pauli terms, giving $O(N)$ terms per $L_k$ and $O(N^2)$ terms for all $N$ jump operators.

\item \textbf{Decompose ancilla projectors $\ket{b}\bra{k}$} using the standard computational-basis-to-Pauli mapping. For $m=1$ there are $O(N)$ first-level projectors, each costing $O(2^{a_{\mathrm{first}}})=O(N)$, giving $O(N^2)$. For $m=2$ the subspace-separated encoding has $O(N)$ first-level projectors ($O(N^2)$ total) and $O(N^2)$ second-level product projectors; each second-level projector is decomposed in the second subspace ($O(2^{a_{\mathrm{second}}})=O(N^2)$) and tensored with the first-subspace vacuum projector ($O(2^{a_{\mathrm{first}}})=O(N)$), giving $O(N^2\cdot N^2\cdot N)=O(N^5)$ for the projector step.

\item \textbf{Combine via tensor product}: $P^{\mathrm{(anc)}} \otimes P^{\mathrm{(sys+mode)}} \rightarrow P^{\mathrm{(full)}}$, with coefficient multiplication. For $m=1$, each of the $O(N^2)$ system--mode Pauli terms already carries its jump-channel sum, and combining it with the $O(N)$ ancilla-projector terms of each block gives $O(N^2\cdot N)=O(N^3)$ multiplications. For $m=2$, the double loops over second-level projectors and their Pauli terms in the current implementation scale as $O(N^7)$; this is a classical preprocessing cost only and can be reduced by grouping/caching, but we quote it here to distinguish the theoretical structure from the implemented running time.\footnote{The $O(N^3)$ (for $m=1$) and $O(N^7)$ (for $m=2$) statements describe the worst-case \emph{running time} of the algebraic combination procedure, not the number of output Pauli terms: the exact $m{=}1$ term count grows from 9 at $N{=}1$ to 415 at $N{=}8$ (43 at $N{=}3$; see Table~\ref{tab:n-scaling}), and the $m{=}2$ count is 3583 at $N{=}3$. The circuit depth is therefore set by the output term count, not by the combination complexity.}
\end{enumerate}

For $m=1$, the total complexity of $O(N^3)$ should be contrasted with the $O(4^n)$ cost of brute-force enumeration, where $N$ is the number of pseudomodes and $n = 1 + N + a_{\mathrm{total}}$ is the number of circuit qubits (this count is written $q$ in Sec.~\ref{sec:scalability}). For $N=3$ (six circuit qubits at $m{=}1$, ten at $m{=}2$ under the hardcore encoding), the analytical method produces 43 Pauli terms for $m{=}1$ and 3583 for $m{=}2$ (Table~\ref{tab:n-scaling} and Table~\ref{tab:pareto}, respectively), versus $4^6=4{,}096$ ($m{=}1$) and $4^{10}\approx10^{6}$ ($m{=}2$) brute-force trace evaluations. The decomposition is purely algebraic: it multiplies Pauli strings and evaluates traces, and calls neither matrix exponentiation nor any black-box unitary synthesis.

%% ======================================================================
%%  4. RESULTS AND DISCUSSION
%% ======================================================================
\section{Results and Discussion}
\label{sec:results}

All quantum simulations use Trotter order 2 (Strang splitting) and the ancilla-reset collision model (Sec.~\ref{sec:ancilla-reset}) with subspace-separated ancilla encoding (Sec.~\ref{sec:subspace-encoding}). The system observable is $\langle\sigma_z\rangle(t)$. Multi-Lorentzian BCFs are used exclusively, whose exact exponential decomposition gives zero BCF fitting error and cleanly isolates algorithmic errors. Classical reference solutions are computed via Lindblad master equation integration with the same pseudomode parameters; both the exact-dilated and classical reference use the same hardcore-mapped jump operators $c_k=\sum_l V_{kl}\sigma_l^-$, so $\epsDLL$ does not include the $\dtrunc=2$ boson-truncation error. That truncation error is \emph{not} negligible, however, and is quantified separately in Sec.~\ref{sec:truncation}: it is a model-level approximation that affects all three paths identically and therefore cancels in the \emph{differences} ($\epsTrot$, $\epsDLL$), while leaving every reported trajectory---including $\epstotal$---that of the truncated rather than the true bosonic model. All numbers in this section are therefore internal consistency measures of the truncated model; the truncation error itself, and the choice of local dimension that removes it, are reported in Sec.~\ref{sec:truncation}.

\subsection{Accuracy Validation}
\label{sec:accuracy}

Table~\ref{tab:total-error} shows the total quantum-classical error $\epstotal$ for the circuit-accessible configurations studied; as defined below, it is a maximum over the collision times. Because the ancilla-reset protocol keeps the qubit overhead constant in the number of steps, all $N,m$ combinations considered are realizable without a qubit-budget barrier.

\begin{table}[htbp]
\caption{Total quantum-classical error $\epstotal$ for first-order ($S_1$) and partial second-order ($S_2^{\mathrm{partial}}$) D-L-L embeddings with subspace-separated ancilla-reset collision model, at $\Dt = 0.2$. All values are max norms over the collision times $t_n=n\Dt$ (see text). $T=1.0$ values are from the $N$-scaling pipeline (Sec.~\ref{sec:scalability}, $m=1$ only); $T=2.0$ values are directly measured by the three-way ancilla-reset pipeline (Sec.~\ref{sec:accuracy}). All configurations are circuit-accessible with ancilla-reset.}
\label{tab:total-error}
\begin{center}
\begin{tabular}{cccccc}
\toprule
$N$ & $T$ & $n_{\mathrm{steps}}$ & $m{=}1$ $\epstotal$ & $m{=}2$ $\epstotal$ & Ratio $m{=}2/m{=}1$ \\
\midrule
1 & 1.0 & 5  & $3.50 \times 10^{-3}$ & \tnote{a} & --- \\
1 & 2.0 & 10 & $6.73 \times 10^{-3}$ & $3.06 \times 10^{-3}$ & 0.45 \\
2 & 1.0 & 5  & $7.47 \times 10^{-3}$ & \tnote{a} & --- \\
2 & 2.0 & 10 & $7.99 \times 10^{-3}$ & $5.06 \times 10^{-3}$ & 0.63 \\
3 & 1.0 & 5  & $9.38 \times 10^{-3}$ & \tnote{a} & --- \\
3 & 2.0 & 10 & $9.38 \times 10^{-3}$ & $6.59 \times 10^{-3}$ & 0.70 \\
\bottomrule
\end{tabular}
\begin{tablenotes}
\item[a] The $N$-scaling pipeline (Sec.~\ref{sec:scalability}, $T=1.0$) was run at $m=1$ only; no $m=2$ $T=1.0$ three-way run exists.
\end{tablenotes}
\end{center}
\end{table}

\begin{figure}[htbp]
\centering
\PaperFig{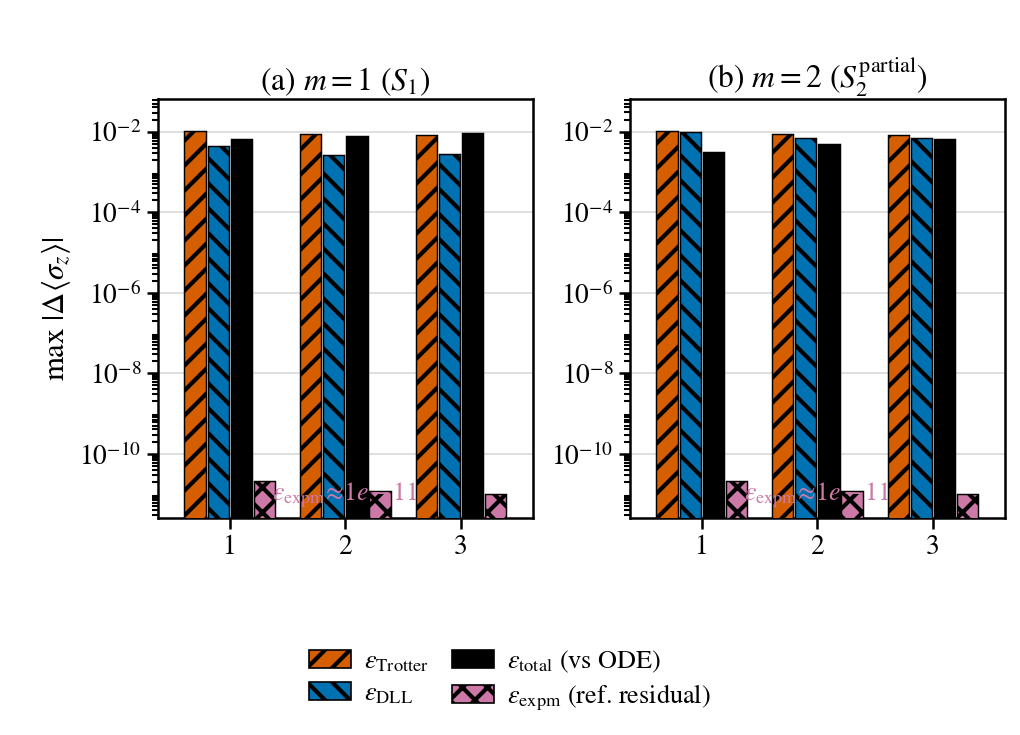}
\caption{Algorithmic error decomposition at $T{=}2.0$, $\Dt{=}0.2$, evaluated at the eleven collision times $t_n=n\Dt$ for $N=1,2,3$. Bars: $\epsTrot$ (Trotter discretization), $\epsDLL$ (D-L-L truncation), $\epstotal$, and the expm-versus-ODE reference difference $\varepsilon_{\mathrm{expm}}$, which sets the numerical floor. (a) $S_1$ ($m{=}1$): $\epsTrot$ exceeds $\epsDLL$ at every $N$; $\epstotal$ lies between the two components at $N=1,2$ and exceeds both at $N=3$, the one row in which the two deviations share a sign at both of their own maxima. (b) $S_2^{\mathrm{partial}}$ ($m{=}2$): $\epsTrot$ is essentially unchanged while $\epsDLL$ grows by $2.2$--$2.6\times$, and $\epstotal$ now falls below both components at all three $N$; in every row the largest pointwise sum is attained at a time at which neither component is separately maximal, so it is not required to exceed either term.}
\label{fig:error-decomposition}
\end{figure}

The $\epstotal$ values display two notable features (Fig.~\ref{fig:error-decomposition}). First, for $m=1$ the maximum error grows from $T=1.0$ to $T=2.0$ by $1.9\times$ at $N=1$, by $7\%$ at $N=2$, and is unchanged at $N=3$; a near-proportional growth at $N=1$ is what linear accumulation in the step count would give, so the informative cases are $N=2,3$, where doubling the number of steps barely changes the maximum. This is consistent with the long-time behavior analyzed in Sec.~\ref{sec:long-time}. Second, the $m{=}2$ embedding yields a smaller total error at all three $N$ values (ratios $0.45$, $0.63$ and $0.70$ at $N=1,2,3$), a reduction of $1.4$--$2.2\times$ relative to $m{=}1$. As Table~\ref{tab:error-decomposition} shows, this is not a reduction of either error source: $m=2$ leaves the Trotter error essentially unchanged while increasing the D-L-L truncation error by $2.2$--$2.6\times$. The reason the total still falls is one of bookkeeping rather than of physics: $\epstotal$ is the maximum of the pointwise sum $\Delta_{\mathrm{Trot}}(t_n)+\Delta_{\mathrm{DLL}}(t_n)$, and in every one of the six rows the largest pointwise sum is attained at a collision time at which neither component is separately maximal, so it need not exceed the largest value of either term taken separately. The resource cost of $m{=}2$, however, is much larger ($831$--$3583$ Pauli terms at $N=2,3$ vs.\ $31$--$43$ for $m{=}1$), so the resource--accuracy trade-off still favors $m{=}1$ for practical use.

\paragraph{Error decomposition via exact-dilated separation.}
To separate the Trotter discretization error from the D-L-L truncation error, we compare three trajectories: (A) the Trotter circuit implementing the exact (unmerged) generator, (B) the same generator evolved by the exact matrix exponential $\exp(-i\Gen)$, and (C) the classical Lindblad reference. Trajectories (A) and (B) are both collision models: they advance in steps of $\Dt$ with a fresh ancilla per step, so they are defined only at the collision times $t_n=n\Dt$. Trajectory (B) applies $\exp(-i\Gen)$ exactly and therefore carries no Trotter error, but it is not a continuous-time reference---interpolating it between collision times describes a different dynamics that neither trajectory follows. We therefore evaluate every error measure at the collision times,
\begin{equation}
\begin{aligned}
\epsTrot &= \max_{n}|\langle\sigma_z\rangle_A(t_n) - \langle\sigma_z\rangle_B(t_n)|,\\
\epsDLL &= \max_{n}|\langle\sigma_z\rangle_B(t_n) - \langle\sigma_z\rangle_C(t_n)|,
\end{aligned}
\end{equation}
with $t_n=n\Dt$, $n=0,\dots,T/\Dt$. Both are maxima over the same nodes, so $\epstotal \le \epsTrot + \epsDLL$. Because the three trajectories satisfy $\Delta_{\mathrm{total}}(t_n)=\Delta_{\mathrm{Trot}}(t_n)+\Delta_{\mathrm{DLL}}(t_n)$ identically, this inequality is a property of the norm rather than an independent check of either component, and we consequently quote $\epsTrot$ and $\epsDLL$ separately throughout. The difference $(\epsTrot+\epsDLL)-\epstotal$, which we call the slack, is a property of taking the maximum of a pointwise sum rather than the sum of two maxima. Reading the trajectories node by node, the two deviations carry opposite signs at the node where they are largest in four of the six rows of Table~\ref{tab:error-decomposition} and at the node where their sum is largest in three of the six; the slack varies accordingly and we attach no mechanism to it. All three quantities are computed on the same set of collision times, eleven of them at $T=2.0$ and $\Dt=0.2$. The classical reference itself is internally validated by the expm-vs-ODE check $\varepsilon_{\mathrm{expm}}=\max_t|\langle\sigma_z\rangle_{\mathrm{expm}}-\langle\sigma_z\rangle_{\mathrm{ODE}}|\sim10^{-11}$ in every configuration up to $N=6$, and the exact-dilated reference by construction shares the collision structure of the circuit.

\begin{table}[htbp]
\caption{Algorithmic error decomposition at $\Dt = 0.2$, $T = 2.0$, directly measured by the three-way ancilla-reset pipeline. All entries are max norms over the eleven collision times $t_n=n\Dt$. The slack $(\epsTrot+\epsDLL)-\epstotal$ is $8.43\times10^{-3}$, $17.6\times10^{-3}$, $3.43\times10^{-3}$, $10.5\times10^{-3}$, $1.71\times10^{-3}$ and $8.69\times10^{-3}$ for the six rows in order.}
\label{tab:error-decomposition}
\begin{center}
{\small\setlength{\tabcolsep}{6pt}%
\begin{tabular}{ccccc}
\toprule
$N$ & $m$ & $\epsTrot$ & $\epsDLL$ & $\epstotal$ \\
\midrule
1 & 1 & $1.070 \times 10^{-2}$ & $4.45 \times 10^{-3}$ & $6.73 \times 10^{-3}$ \\
1 & 2 & $1.065 \times 10^{-2}$ & $1.00 \times 10^{-2}$ & $3.06 \times 10^{-3}$ \\
2 & 1 & $8.77 \times 10^{-3}$ & $2.65 \times 10^{-3}$ & $7.99 \times 10^{-3}$ \\
2 & 2 & $8.69 \times 10^{-3}$ & $6.91 \times 10^{-3}$ & $5.06 \times 10^{-3}$ \\
3 & 1 & $8.34 \times 10^{-3}$ & $2.75 \times 10^{-3}$ & $9.38 \times 10^{-3}$ \\
3 & 2 & $8.30 \times 10^{-3}$ & $6.98 \times 10^{-3}$ & $6.59 \times 10^{-3}$ \\
\bottomrule
\end{tabular}}
\end{center}
\end{table}

Two observations emerge. \textbf{First}, $\epstotal$ is the maximum of the pointwise sum $\Delta_{\mathrm{Trot}}(t_n)+\Delta_{\mathrm{DLL}}(t_n)$ and can fall well below either component taken on its own; the slack of Table~\ref{tab:error-decomposition} is larger than $\epstotal$ itself in four of the six rows, so we quote $\epsTrot$ and $\epsDLL$ separately and treat the sum as a bookkeeping quantity rather than as a physical cancellation mechanism. \textbf{Second}, at $T=2.0$ and $\Dt=0.2$ the $m{=}2$ embedding changes the Trotter error by at most $\sim1\%$ but increases the D-L-L truncation error by $2.2$--$2.6\times$, consistent with the partial second-order channel set of Sec.~\ref{sec:second-order}. The total deviation is nevertheless $1.4$--$2.2\times$ smaller for $m{=}2$ at all three $N$ (Table~\ref{tab:total-error}); given that the $m{=}2$ generator carries $3$--$83\times$ more Pauli terms (Table~\ref{tab:pareto}), $m{=}1$ remains the appropriate truncation order for the accuracy levels targeted here.

\subsection{Boson Fock-Space Truncation Error}
\label{sec:truncation}

The errors decomposed above are algorithmic: they measure how well the circuit reproduces the \emph{truncated} pseudomode model. The truncation of Eq.~\eqref{eq:truncated-boson} is a separate, model-level approximation, and because $\hat{H}_{SA}$ does not conserve excitation number it cannot be assumed small. We quantify it by solving the same coupled Lindblad master equation with the $\dtrunc$-level operators of Eq.~\eqref{eq:truncated-boson} for $\dtrunc$ up to $8$, using sparse Liouvillian integration on the system-plus-modes state space (dimension $2\dtrunc^N$), and comparing the resulting trajectories,
\begin{equation}
\epsTrunc(\dtrunc) = \max_{t \le T}\bigl|\langle\sigma_z\rangle_{\dtrunc}(t) - \langle\sigma_z\rangle_{d_{\mathrm{ref}}}(t)\bigr| ,
\label{eq:eps-trunc}
\end{equation}
where $d_{\mathrm{ref}} = 12, 10, 8$ for $N = 1, 2, 3$ and the largest numerically accessible dimension for $N\ge4$. Convergence of the reference is measured by the residual top-level population $\ptop$ of Eq.~\eqref{eq:ptop}: in the default and strong-damping regimes it falls to $2.9\times10^{-9}$ and $3.9\times10^{-12}$ by $\dtrunc{=}8$, whereas in the weak-damping regime it reaches only $1.7\times10^{-7}$ at that dimension. For $N\ge4$ the largest numerically accessible reference is itself unconverged: in the default regime $\ptop=8.0\times10^{-4}$ at $N{=}4$ (to be compared with $9.8\times10^{-2}$ at $\dtrunc{=}2$) and $\ptop=1.3\times10^{-2}$ at $N=5,6$, and across the three damping regimes the $N\ge4$ references span $\ptop=5.9\times10^{-5}$--$3.8\times10^{-2}$. The $N\le3$ entries are therefore converged truncation errors; the $N=4$ entry is an estimate whose reference residual is an order of magnitude below the quoted value, and the $N=5,6$ entries carry a reference residual comparable to the quoted value and should be read as $O(10^{-2})$ only.

\begin{table*}[tbp]
\caption{Boson Fock-space truncation error $\epsTrunc(\dtrunc)$ of Eq.~\eqref{eq:eps-trunc} for the hardcore ($\dtrunc{=}2$) and higher-truncation models, at $T{=}1.0$ ($\Dt{=}0.05$), in the default, weak-damping ($\gamma_k\times0.1$) and strong-damping ($\gamma_k\times3$) regimes. The last column is the maximum single-mode occupation $\max_t\max_k\langle\hat{b}_k^\dagger\hat{b}_k\rangle$ of the reference solution, taken from a long-time run ($T{=}10$) for $N\le3$ and from the $T{=}2.0$ run for $N\ge4$. A ``---'' marks a dimension that is itself the reference, so no truncation error can be quoted against it. For $N=1,2,3$ in the default and strong-damping regimes the reference is converged ($\ptop<10^{-8}$ at $\dtrunc{=}8$) and those entries are genuine truncation errors; in the weak-damping regime $\ptop$ reaches only $1.7\times10^{-7}$, and for $N\ge4$ the attainable reference is unconverged ($\ptop=8\times10^{-4}$ at $N{=}4$ and $1.3\times10^{-2}$ at $N{=}5,6$), so those rows are estimates: the $N{=}4$ value is reliable at the quoted precision, while the $N=5,6$ values are indicative of an $O(10^{-2})$ truncation error rather than converged values.}
\label{tab:truncation}
\begin{center}
\setlength{\tabcolsep}{4pt}
\scriptsize
\begin{tabular}{cccccccc}
\toprule
$N$ & $\gamma_k\times$ & $\dtrunc{=}2$ & $3$ & $4$ & $6$ & $8$ & $\max\langle\hat{b}^\dagger\hat{b}\rangle$ \\
\midrule
1 & 1   & $2.49\times10^{-2}$ & $1.17\times10^{-3}$ & $3.1\times10^{-5}$ & $2.2\times10^{-8}$ & $3.0\times10^{-11}$ & 0.112 \\
1 & 0.1 & $3.08\times10^{-2}$ & $1.88\times10^{-3}$ & $7.0\times10^{-5}$ & $1.6\times10^{-8}$ & $7.0\times10^{-11}$ & 0.176 \\
1 & 3   & $1.59\times10^{-2}$ & $4.8\times10^{-4}$ & $7.7\times10^{-6}$ & $4.6\times10^{-9}$ & $2.2\times10^{-12}$ & 0.055 \\
2 & 1   & $2.34\times10^{-2}$ & $9.6\times10^{-4}$ & $2.2\times10^{-5}$ & $2.0\times10^{-8}$ & $2.4\times10^{-11}$ & 0.118 \\
2 & 0.1 & $2.76\times10^{-2}$ & $1.54\times10^{-3}$ & $5.1\times10^{-5}$ & $1.3\times10^{-8}$ & $5.7\times10^{-11}$ & 0.191 \\
2 & 3   & $1.64\times10^{-2}$ & $4.0\times10^{-4}$ & $5.4\times10^{-6}$ & $4.6\times10^{-9}$ & $1.8\times10^{-12}$ & 0.055 \\
3 & 1   & $2.06\times10^{-2}$ & $8.3\times10^{-4}$ & $1.9\times10^{-5}$ & $1.8\times10^{-8}$ & --- & 0.122 \\
3 & 0.1 & $2.39\times10^{-2}$ & $1.34\times10^{-3}$ & $4.4\times10^{-5}$ & $1.1\times10^{-8}$ & --- & 0.198 \\
3 & 3   & $1.48\times10^{-2}$ & $3.3\times10^{-4}$ & $4.5\times10^{-6}$ & $4.1\times10^{-9}$ & --- & 0.056 \\
\midrule
4 & 1   & $1.88\times10^{-2}$ & $7.9\times10^{-4}$ & --- & --- & --- & 0.124 \\
4 & 0.1 & $2.18\times10^{-2}$ & $1.30\times10^{-3}$ & --- & --- & --- & 0.202 \\
4 & 3   & $1.36\times10^{-2}$ & $3.1\times10^{-4}$ & --- & --- & --- & 0.057 \\
5,6 & 1   & $1.87$--$1.89\times10^{-2}$ & --- & --- & --- & --- & 0.124--0.125 \\
5,6 & 0.1 & $2.22$--$2.23\times10^{-2}$ & --- & --- & --- & --- & 0.199--0.200 \\
5,6 & 3   & $1.31$--$1.33\times10^{-2}$ & --- & --- & --- & --- & 0.057 \\
\bottomrule
\end{tabular}
\end{center}
\end{table*}

Three conclusions follow (Table~\ref{tab:truncation}). \emph{(i) The hardcore truncation error is not small and does not decay with $N$.} At $T{=}1.0$ the hardcore model deviates from the converged reference by $\epsTrunc(2) = 1.5$--$3.1\times10^{-2}$ for $N=1$--$3$, and the $N=4$--$6$ estimates, whose reference is itself unconverged, remain at the same $10^{-2}$ level ($1.3$--$2.2\times10^{-2}$); at $T{=}2.0$ the same quantity reaches $1.4$--$6.7\times10^{-2}$. This is larger than the total algorithmic error of the circuit: for $N=1$--$3$ in the default regime, $\epsTrunc(2)/\epstotal = 7.1, 3.1$ and $2.2$, and in the weak-damping regime at $N=1$ it is $5.3$. In other words, a single-qubit-per-mode encoding, run on a perfect quantum computer with zero Trotter error, would still deviate from the true bosonic pseudomode dynamics by a few percent of $\langle\sigma_z\rangle$.

\begin{figure}[t]
\centering
\PaperFig{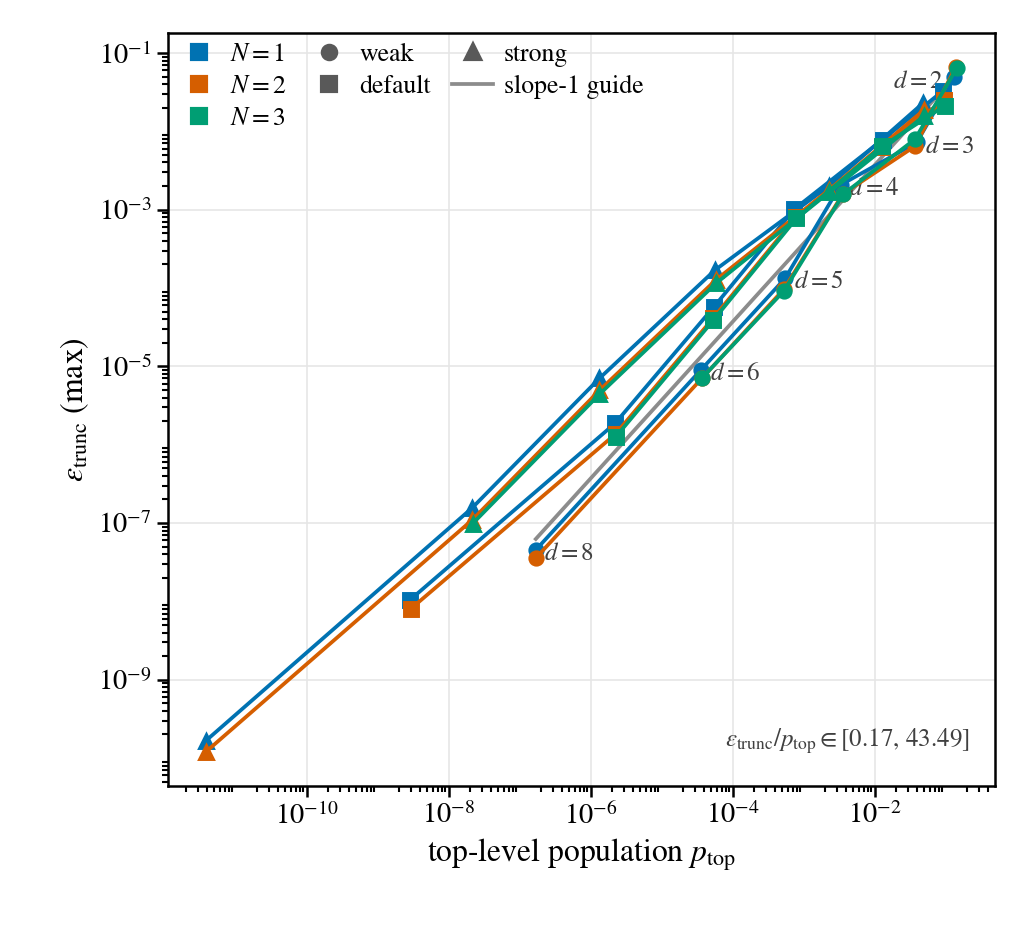}
\caption{Truncation error $\epsTrunc(\dtrunc)$ against the top-level population $\ptop$ of Eq.~\eqref{eq:ptop}, for the nine $N\times$damping configurations, from trajectories integrated
to $T{=}2.0$ with output step $\Dt{=}0.05$. Each series follows one configuration as $\dtrunc$ increases over the six truncations $\dtrunc = 2,3,4,5,6,8$ (Table~\ref{tab:truncation} lists a five-point subset of these, evaluated at
$T{=}1.0$); the two quantities track each other over about seven decades, supporting $\ptop$ as the convergence diagnostic to monitor. The $N{=}3$ end points at $\dtrunc{=}8$ are omitted because the reference solution has converged there and $\epsTrunc$ vanishes.}
\label{fig:fock-truncation}
\end{figure}

\emph{(ii) The BCF gives no protection, and the controlling parameter is the top-level population.} The single-excitation sector of the truncated model is exactly $\dtrunc$-independent: for $N\le3$ and every $\dtrunc\in\{2,3,4,6,8\}$ we find the truncated $\hat{H}_A$ and $\boldsymbol{D}_A$ restricted to that sector, and the resulting $C^c(t)$, to agree with their $\dtrunc{=}2$ counterparts to machine precision ($\le10^{-16}$). The exactness premise of Sec.~\ref{sec:clp-formalism} is therefore satisfied identically by every truncation we checked, including the hardcore one, and cannot be used to justify it. What does control the error is $\ptop$: for $N{=}1$, default regime and $T{=}2.0$, at $\dtrunc = 2,3,4,6,8$ we obtain $\ptop = 9.2\times10^{-2}, 1.3\times10^{-2}, 7.4\times10^{-4}, 2.2\times10^{-6}, 2.9\times10^{-9}$ and the corresponding $\epsTrunc = 3.3\times10^{-2}, 7.8\times10^{-3}, 1.0\times10^{-3}, 1.9\times10^{-6}, 1.0\times10^{-8}$; in this configuration the two track each other to within a factor of four over seven decades (the envelope over all nine configurations is wider; Fig.~\ref{fig:fock-truncation}). Mean occupation is \emph{not} the right diagnostic for $\dtrunc>2$: the converged occupations (last column of Table~\ref{tab:truncation}) are $0.11$--$0.13$ in the default regime---already only an order of magnitude below unity---and reach $0.20$ in the weak-damping regime, while the hardcore model under-reports them by $10$--$27\%$ because it cannot populate the levels that the true mode occupies. For $\dtrunc = 2$ the two diagnostics coincide, $\ptop = \langle\hat{b}_k^\dagger\hat{b}_k\rangle$, which is why an occupation of $\sim0.1$ can coexist with a $3\%$ error in the observable (Fig.~\ref{fig:fock-truncation}).

\emph{(iii) The truncation is cheap to remove.} The error falls by one to two orders of magnitude per added level, and for $N\le3$ at $T{=}1.0$ it is already below the algorithmic error at $\dtrunc{=}3$ ($3.3\times10^{-4}$--$1.9\times10^{-3}$ over the nine configurations) and below $10^{-4}$ at $\dtrunc{=}4$ ($4.5\times10^{-6}$--$7.0\times10^{-5}$); the corresponding statement for the $N\ge4$ rows is weaker, since those entries rest on an unconverged reference. The cost is a larger local register: a $\dtrunc$-level mode needs $\lceil\log_2\dtrunc\rceil$ qubits instead of one, so the mode register grows from $N$ to $N\lceil\log_2\dtrunc\rceil$ qubits and the classical reference from $2\cdot2^N$ to $2\dtrunc^N$ dimensions. Two-qubit modes ($\dtrunc{=}4$) therefore double the mode-register width while reducing the model error by roughly three orders of magnitude ($4.4\times10^{2}$--$3.3\times10^{3}$ over the nine configurations); this is the natural next step for the encoding and is recorded in Sec.~\ref{sec:limitations}.

Finally, we note that the coupled-Lindblad pseudomode construction we build on is formulated for untruncated bosonic modes, and its exactness guarantee is a statement about the BCF; to our knowledge no Fock-truncation analysis accompanies it. This is not unusual: in numerically exact hierarchical-equation approaches the bosonic Fock space is likewise truncated by a convergence test rather than an a priori argument (see, e.g., the bosonic mode truncation in QuTiP-BoFiN~\cite{lambert2023qutip}), and explicit a priori bounds on the required effective environment dimension exist only in restricted settings and grow unfavorably with memory depth~\cite{luchnikov2019simulation}. The results above show why the BCF condition cannot substitute for such a test in the pseudomode construction, and identify the population of the highest retained level, Eq.~\eqref{eq:ptop}, as the quantity to monitor when the construction is mapped onto qubits.

\subsection{Trotter Convergence and D-L-L Scaling}
\label{sec:error-analysis}

\begin{figure}[t]
\centering
\PaperFig{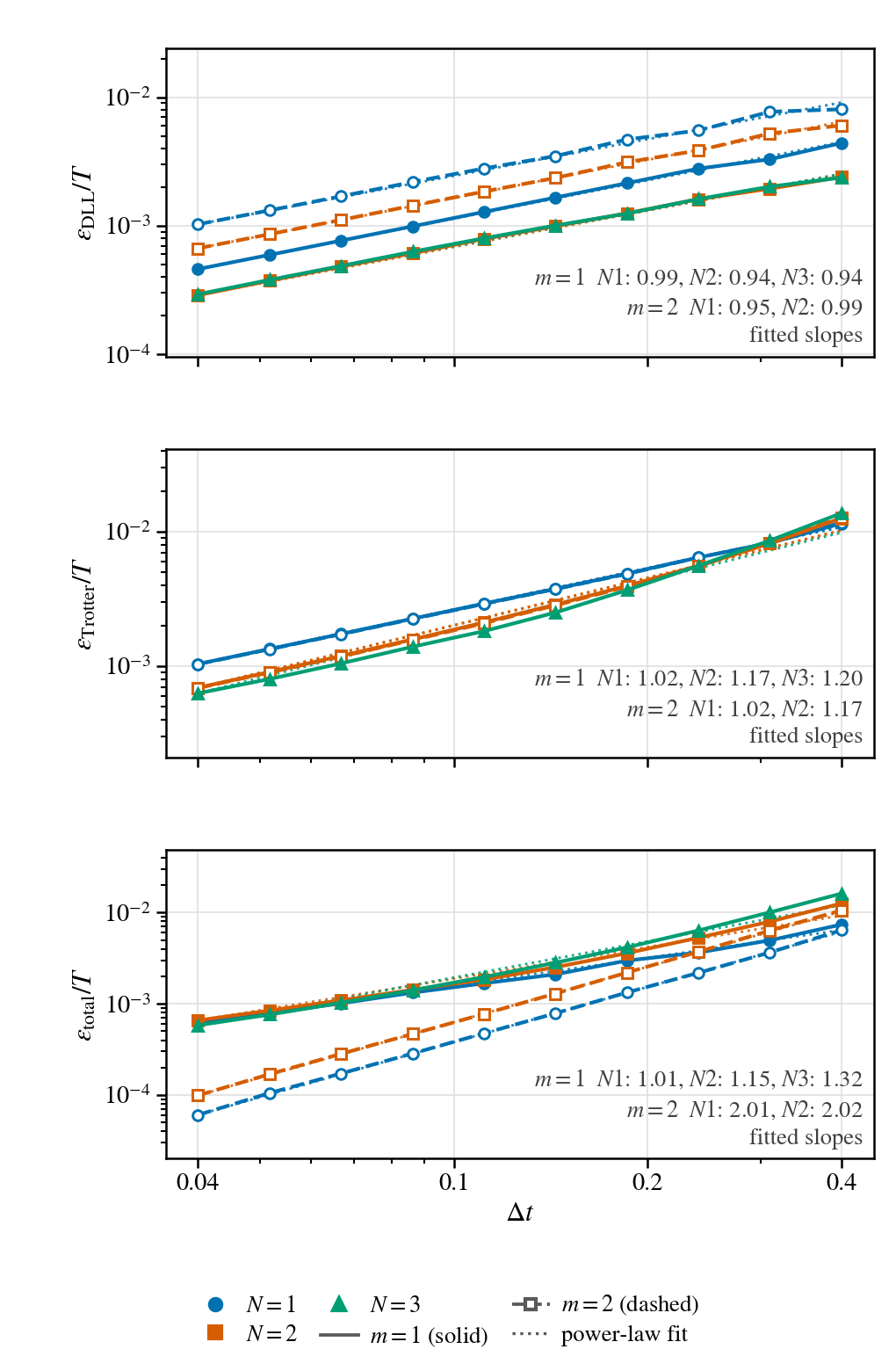}
\caption{Convergence of $\epsTrot/T$ and $\epsDLL/T$ vs.\ $\Dt$ for $S_1$ ($m{=}1$, solid) and $S_2^{\mathrm{partial}}$ ($m{=}2$, dashed), $N{=}1$--$3$ (top), and $\epstotal/T$ (bottom), with power-law fits. All quantities are evaluated at the collision times $t_n=n\Dt$, and every $\Dt$ is shown over the common window $t\le1.8582$ that all ten values cover (see text); the annotated slopes are fitted on that same window. $N{=}3$ shows $m{=}1$ only (the $m{=}2$ scan was trimmed); all $\Dt$ values are circuit-accessible with ancilla-reset.}
\label{fig:dll-convergence}
\end{figure}

The D-L-L truncation error is bounded by~\cite{ding2024simulating}
\begin{equation}
\|\rho_{S+M}^{\mathrm{DLL}}(t_n) - \rho_{S+M}^{\mathrm{exact}}(t_n)\|_1 \le C_{\mathrm{DLL}} \cdot T \cdot (\Dt)^m.
\label{eq:dll-bound}
\end{equation}
Here $\rho_{S+M}^{\mathrm{DLL}}(t_n)$ is the exact-dilated trajectory. The left-hand side is a \emph{state-level} trace distance on the system-plus-modes space, whereas the $\epsDLL$ defined in Sec.~\ref{sec:accuracy} is an \emph{observable-level} maximum deviation of $\langle\sigma_z\rangle$; the observable-level quantity is bounded by the state-level one but the two are not the same object, so Eq.~\eqref{eq:dll-bound} constrains $\epsDLL$ without coinciding with it. We checked both levels at $N=1$, $T=2.0$, using the continuous Lindblad solution of the same truncated model as the reference: the state-level distance scales linearly in $\Dt$, with a fitted $C_{\mathrm{DLL}}=0.031$--$0.033$ over $\Dt\in[0.04,0.4]$, and the corresponding observable-level error is about three times smaller. We did not estimate $C_{\mathrm{DLL}}$ for $m=2$ or for $N>1$, so the bound is used here as a consistency check on the scaling rather than as a numerically saturated inequality. For $m=2$, this bound applies only to the full second-order D-L-L construction; our partial channel set $S_2^{\mathrm{partial}}$ (see Sec.~\ref{sec:second-order}) is not guaranteed to satisfy the $\mathcal{O}(T\cdot\Dt^{2})$ scaling, and its empirical convergence is analyzed below (Fig.~\ref{fig:dll-convergence}).

Fig.~\ref{fig:dll-convergence} shows the convergence of the separated error components for $S_1$ ($m{=}1$) and $S_2^{\mathrm{partial}}$ ($m{=}2$) at $N=1$--$3$, scanning ten $\Dt$ values from $0.04$ to $0.4$ (all circuit-accessible with ancilla-reset); the $N{=}3$ $m{=}2$ record is empty---the $m{=}2$ generator carries $3583$ Pauli terms at $N{=}3$, so only its single $T{=}2.0$ measurement is reported in Table~\ref{tab:error-decomposition}. Every error is evaluated at the collision times $t_n=n\Dt$ where the collision model is defined. The stored step counts are ceiling-based while the native node grid of each trajectory is rounding-based, so for three of the ten $\Dt$ values the run stops before $T=2.0$ and for five it runs slightly past. Both cases produce spurious tail values in the stored fine-grid analysis: for the short runs the circuit curve is held constant past its last collision time while the reference keeps evolving, and for the long runs the reference---tabulated only up to $T=2.0$---is held constant while the circuit keeps evolving, so that node error becomes the reference's own drift $\approx|\dot z|\times$ overshoot. At $\Dt=0.31$ the first effect inflates the stored value by $3\times$; at $\Dt=0.0517$ the second accounts for the largest node error of the $m{=}2$ runs. The fits and the figure therefore use the common window $t\le1.8582$ that every $\Dt$ covers. Fitted exponents are weighted log-log least-squares estimates on that common window (weight $1/\max(\varepsilon,\varepsilon_{\min})$, with the noise-floor cutoff $n_{\mathrm{effective}}$ denoting the number of $\Dt$ points whose error exceeds $3\times$ the estimated floor).

Two features stand out. First, the D-L-L component scales as $\Dt^{p}$ with $p=0.94$--$0.99$ for $m{=}1$ ($0.989$, $0.942$ and $0.938$ at $N=1,2,3$) and as $\Dt^{p}$ with $p=0.95$--$0.99$ for $m{=}2$ ($0.948$ and $0.986$ at $N=1,2$): over the accessible range the truncation error is essentially linear in $\Dt$ for both orders, so the $m{=}2$ bound $\propto(\Dt)^2$ of Eq.~\eqref{eq:dll-bound} is not realized by the partial channel set $S_2^{\mathrm{partial}}$, and at fixed $\Dt$ the $m{=}2$ truncation error is \emph{larger} than the $m{=}1$ value ($2.23$--$2.34\times$ at the smallest $\Dt$ for $N=1,2$). This is consistent with the construction of Sec.~\ref{sec:second-order}, which retains only part of the second-order channel set.

The Trotter component scales as $\Dt^{p}$ with $p=1.02$--$1.20$ for both orders ($1.020$, $1.171$ and $1.196$ at $N=1,2,3$ for $m{=}1$; $1.021$ and $1.171$ at $N=1,2$ for $m{=}2$). This is not a pre-asymptotic accident of the accessible range but a consequence of the ancilla parity that the collision model imposes. For a single Strang step the leading $\Dt^2$ term of the symmetric splitting is built from the triple-nested commutator $[H_{\mathrm{tot}},[H_{\mathrm{tot}},L_k]]$ and its conjugate; that operator is odd under the ancilla parity of the dilated generator, while any system observable is reached through the partial trace, which projects onto the even sector. The sandwich $P_{00}\,(\cdot)\,P_{00}$ that defines its contribution therefore vanishes identically---its norm still scales as $\Dt^{5/2}$ per step, but its projection is exactly zero at every $\Dt$. The leading term that survives the projection is instead of the $[L,[L,H_{\mathrm{tot}}]]$ type, which is even under the parity, enters at order $\Dt^2$ per step, and accumulates over $T/\Dt$ steps into a first-order dependence of the observable error on $\Dt$. The measured exponents are consistent with that surviving order: a direct reconstruction of the Trotter error from the per-step generator confirms the $\Dt^2$ scaling of its even part and the $\Dt^{5/2}$ scaling of its odd part, and shows that the even part is the one that reaches the observable.

Second, the bottom panels show that $\epstotal$ converges near-linearly for $m{=}1$ (slopes $1.01$, $1.15$, $1.32$ at $N=1,2,3$) while the $m{=}2$ total-error slopes are $2.01$ and $2.02$ at $N=1,2$. Because $m{=}2$ leaves the Trotter component essentially unchanged and increases the D-L-L component, this difference cannot be attributed to either component alone: by construction $\epstotal$ is the maximum of a pointwise sum, so its scaling with $\Dt$ is a property of how the two deviations combine at the collision times. We therefore report it as a measured feature of the error budget rather than as evidence that the partial second-order embedding is intrinsically more accurate.

\subsection{Long-Time Stability and Trotter Error Saturation}
\label{sec:long-time}

A key advantage of the ancilla-reset protocol is the ability to simulate long evolution times with $O(N)$ qubit overhead, without the ancilla count growing with the number of steps. To characterize the long-time error behavior, we propagated a single incremental ancilla-reset density-matrix trajectory per $N$ up to $T = 10.0$ for $N=1,3$ ($m=1$, $\Dt=0.2$, Trotter order 2), and evaluated the maximum error on the prefixes $[0,T]$ with $T = 1.0, 2.0, 5.0, 10.0$ (Table~\ref{tab:long-time}), together with the node sum $\sum_n|\Delta_{\mathrm{Trot}}(t_n)|\Dt$. Because the rows at different $T$ are prefix maxima of the \emph{same} trajectory, they are nondecreasing in $T$ by construction and are not independent multi-run measurements; the plateau says only that the largest deviation of each run occurs before $T=2$---at $t_n=1.8$ for $N=1$ and $t_n=1.2$ for $N=3$---and does not grow afterwards.

\begin{table}[htbp]
\caption{Long-time behavior of a single incremental ancilla-reset trajectory at $\Dt{=}0.2$ ($N=1,3$, $m=1$), evaluated at the collision times $t_n=n\Dt$, with $n$ the number of steps. The $T=2,5,10$ rows are prefix maxima of the same $T=10$ run, so equality at $T\ge2$ follows by construction; $t_n^{\max}$ is the collision time at which the prefix maximum is attained. The last column is the node sum $\sum_n|\Delta_{\mathrm{Trot}}(t_n)|\Dt$, which involves no interpolation and keeps growing.}
\label{tab:long-time}
\begin{center}
{\footnotesize\setlength{\tabcolsep}{3pt}%
\begin{tabular}{ccccccc}
\toprule
$N$ & $T$ & $n$ & $\epsTrot^{\max}$ & $t_n^{\max}$ & $\epsTrot/n$ & $\sum_n|\Delta_{\mathrm{Trot}}|\Dt$ \\
\midrule
1 & 1.0 & 5  & $2.24 \times 10^{-3}$ & 1.0 & $4.49 \times 10^{-4}$ & $7.1 \times 10^{-4}$ \\
1 & 2.0 & 10 & $1.07 \times 10^{-2}$ & 1.8 & $1.07 \times 10^{-3}$ & $9.3 \times 10^{-3}$ \\
1 & 5.0 & 25 & $1.07 \times 10^{-2}$ & 1.8 & $4.28 \times 10^{-4}$ & $2.09 \times 10^{-2}$ \\
1 & 10.0 & 50 & $1.07 \times 10^{-2}$ & 1.8 & $2.14 \times 10^{-4}$ & $3.55 \times 10^{-2}$ \\
\midrule
3 & 1.0 & 5  & $7.88 \times 10^{-3}$ & 1.0 & $1.58 \times 10^{-3}$ & $4.0 \times 10^{-3}$ \\
3 & 2.0 & 10 & $8.34 \times 10^{-3}$ & 1.2 & $8.34 \times 10^{-4}$ & $1.16 \times 10^{-2}$ \\
3 & 5.0 & 25 & $8.34 \times 10^{-3}$ & 1.2 & $3.33 \times 10^{-4}$ & $2.26 \times 10^{-2}$ \\
3 & 10.0 & 50 & $8.34 \times 10^{-3}$ & 1.2 & $1.67 \times 10^{-4}$ & $3.66 \times 10^{-2}$ \\
\bottomrule
\end{tabular}}
\end{center}
\end{table}

Two observations emerge from the long-time data.

\begin{figure}[htbp]
\centering
\PaperFig{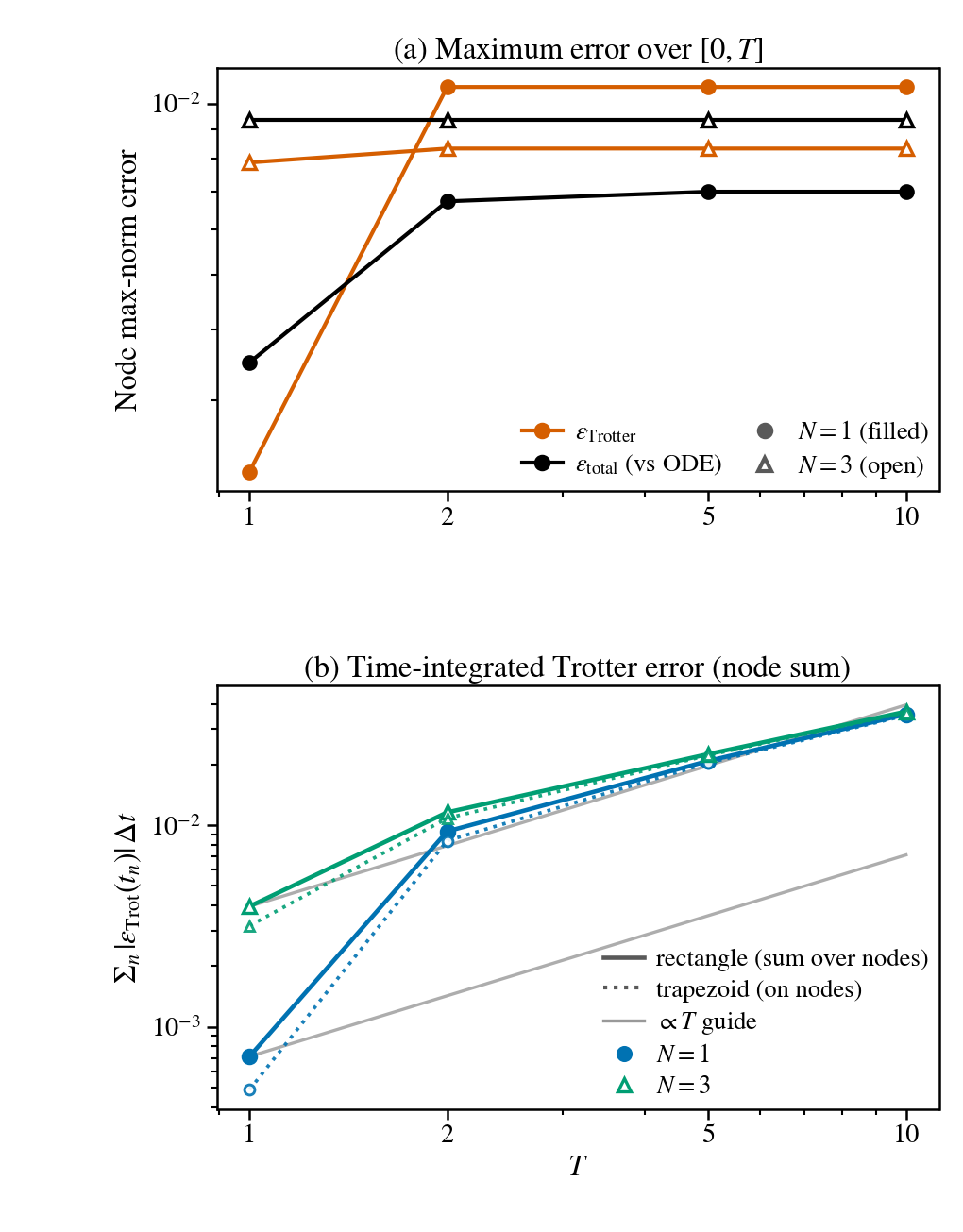}
\caption{Long-time behavior at the collision times ($N=1,3$, $m=1$, $\Dt{=}0.2$). (a) Prefix maxima of the two deviations: filled markers are $N=1$ and open markers $N=3$, circles the Trotter component and triangles the total deviation; both saturate after the initial transient ($t_n\le1.8$ for $N=1$, $t_n\le1.2$ for $N=3$). (b) The node sum $\sum_n|\Delta_{\mathrm{Trot}}(t_n)|\Dt$ keeps increasing; solid is the rectangle rule quoted in Table~\ref{tab:long-time}, dotted the trapezoid rule on the same nodes, and the grey line is the $\propto T$ guide. A single maximum therefore states stability, not the accumulated cost of a long run.}
\label{fig:long-time-stability}
\end{figure}

First, the prefix maximum saturates for $T \ge 2.0$. For both $N=1$ and $N=3$, $\epsTrot$ increases from $T{=}1.0$ to $T{=}2.0$ and then remains constant at $T = 5.0, 10.0$, and the collision time at which the maximum is attained does not move. Since a prefix maximum cannot decrease, the informative question is whether the underlying per-step deviation decays. It does not: the node sum grows from $7.1\times10^{-4}$ at $T{=}1.0$ to $3.55\times10^{-2}$ at $T{=}10.0$ for $N=1$ and from $4.0\times10^{-3}$ to $3.66\times10^{-2}$ for $N=3$, i.e.\ between $T{=}5.0$ and $T{=}10.0$ (a doubling of $T$) by $1.70$ and $1.62$ respectively, which is sublinear, whereas over the full scan from $T{=}1.0$ to $T{=}10.0$ the node sum grows by $50\times$ ($N=1$) and $9.2\times$ ($N=3$), i.e.\ faster than $T$ at $N=1$ and essentially linear in $T$ at $N=3$. The deviation is therefore not confined to an initial burst; what saturates is its maximum, not its cumulative effect (Fig.~\ref{fig:long-time-stability}).

Second, the per-step Trotter error $\epsTrot/n_{\mathrm{steps}}$ decreases with $T$, but this is a metric artifact, not evidence of sublinear physics. As $\epsTrot(\mathrm{max})$ saturates after the first few step intervals, dividing an essentially constant numerator by a growing $n_{\mathrm{steps}}$ produces a trivial $O(1/n_{\mathrm{steps}})$ arithmetic decay. This does \emph{not} imply that Trotter accuracy improves at later steps---rather, the initial transient error is amortized over increasing numbers of steps. The node sum quoted above provides the genuine measure: the late-time deviation keeps growing with $T$ while its maximum does not, and it grows more slowly than the step count in the late-time window ($T{=}5.0\to10.0$), so the error neither accumulates linearly nor vanishes.

The practical implication is that the ancilla-reset collision model remains stable at long $T$ in the max-norm sense: the deviation does not accumulate exponentially and its maximum is bounded over the whole run. It does keep accumulating in the cumulative sense quantified above (sublinearly in the late-time window), and an application that consumes the trajectory over a window rather than at a single time should budget for the node sum rather than for $\epsTrot$. We stress that the observed saturation is an empirical property of the damped dynamics, not a consequence of CPTP contractivity alone: contractivity rules out amplification of previously accumulated errors but only guarantees a linear worst-case accumulation bound. The saturation additionally reflects the decay of the local per-step Trotter errors after the transient.

\subsection{Parameter Sensitivity}
\label{sec:param-sensitivity}

To assess robustness, we performed simulations with three damping strengths (Table~\ref{tab:param-sensitivity}): default ($\gamma_1=0.4$), weak damping (all $\gamma_k$ scaled by $0.1\times$; $\gamma_1\to0.04$), and strong damping (all $\gamma_k$ scaled by $3\times$; $\gamma_1\to1.2$), spanning a factor of 30 ($\approx$1.5 orders of magnitude). We vary the pseudomode damping rates $\gamma_k$ (which control the width of each Lorentzian spectral peak) while keeping the system--mode coupling strengths $g_k$ fixed; the labels ``weak'' and ``strong'' therefore refer to the dissipation strength. All use $m=1$, $T=1.0$, $\Dt=0.2$. The scan is deliberately one-dimensional: neither the couplings $g_k$, nor the mode frequencies $\omega_k$, nor the initial state is varied, so the three regimes probe the dissipation axis only and should not be read as a general robustness statement. All component values below are max norms over the collision times $t_n=n\Dt$; at default damping they reproduce the $N$-scaling pipeline of Table~\ref{tab:n-scaling}.

\begin{table}[htbp]
\caption{Parameter sensitivity: total error and error components across damping regimes (all $\gamma_k$ scaled: weak $=0.1\times$, strong $=3\times$; default $\gamma_1=0.4$; $m=1$, $T=1.0$, $\Dt=0.2$). All entries are max norms over the collision times $t_n=n\Dt$ (six of them here).}
\label{tab:param-sensitivity}
\begin{center}
{\footnotesize\setlength{\tabcolsep}{2pt}%
\begin{tabular}{lccccc}
\toprule
Regime & $N$ & $\epstotal$ & $\epsTrot$ & $\epsDLL$ & $\epsTrot/\epsDLL$ \\
\midrule
Default  & 1 & $3.50 \times 10^{-3}$ & $2.24 \times 10^{-3}$ & $2.28 \times 10^{-3}$ & 0.99$\times$ \\
Default  & 2 & $7.47 \times 10^{-3}$ & $6.14 \times 10^{-3}$ & $2.65 \times 10^{-3}$ & 2.3$\times$ \\
Default  & 3 & $9.38 \times 10^{-3}$ & $7.88 \times 10^{-3}$ & $2.75 \times 10^{-3}$ & 2.9$\times$ \\
\midrule
Weak & 1 & $5.81 \times 10^{-3}$ & $5.69 \times 10^{-3}$ & $2.55 \times 10^{-4}$ & 22$\times$ \\
Weak & 2 & $8.34 \times 10^{-3}$ & $8.20 \times 10^{-3}$ & $2.90 \times 10^{-4}$ & 28$\times$ \\
Weak & 3 & $9.50 \times 10^{-3}$ & $9.32 \times 10^{-3}$ & $3.01 \times 10^{-4}$ & 31$\times$ \\
\midrule
Strong & 1 & $2.31 \times 10^{-3}$ & $7.44 \times 10^{-3}$ & $5.33 \times 10^{-3}$ & 1.4$\times$ \\
Strong & 2 & $2.25 \times 10^{-3}$ & $6.02 \times 10^{-3}$ & $6.50 \times 10^{-3}$ & 0.93$\times$ \\
Strong & 3 & $5.00 \times 10^{-3}$ & $4.11 \times 10^{-3}$ & $6.81 \times 10^{-3}$ & 0.60$\times$ \\
\bottomrule
\end{tabular}}
\end{center}
\end{table}

\begin{figure}[t]
\centering
\PaperFig{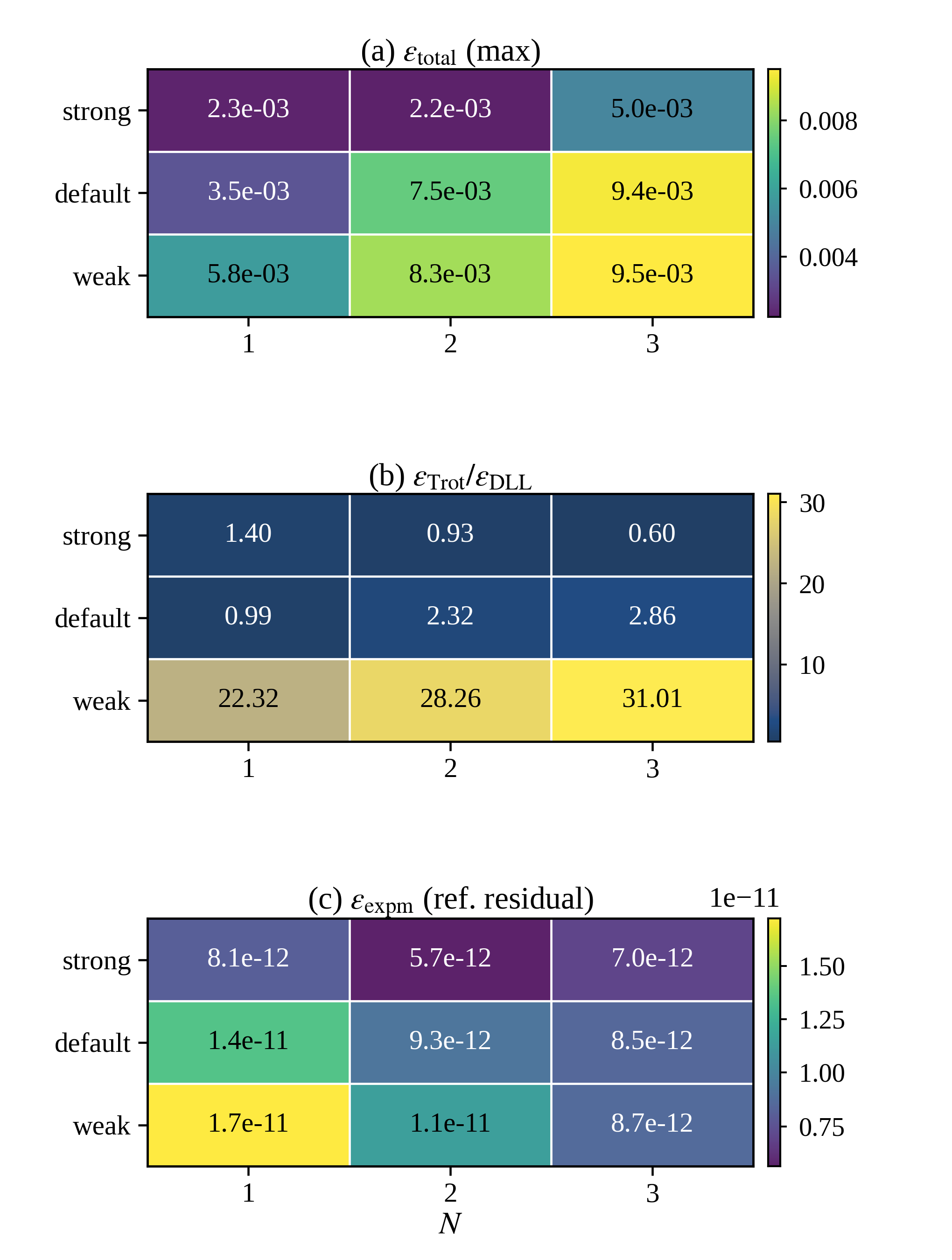}
\caption{Parameter sensitivity at $m{=}1$, $T{=}1.0$, $\Dt{=}0.2$, evaluated at the collision times: (a) $\epstotal$ heatmap; (b) $\epsTrot/\epsDLL$ ratio (Trotter dominates in six of the nine configurations; the truncation error takes over at strong damping and $N\ge2$, and the two nearly coincide at default damping and $N=1$ (they differ by $1.4\%$)); (c) $\varepsilon_{\mathrm{expm}}$ reference residual ($\sim10^{-11}$).}
\label{fig:param-sensitivity}
\end{figure}

The nine configurations of Fig.~\ref{fig:param-sensitivity} span three damping regimes at each $N$. $\epsTrot > \epsDLL$ holds in six of them. In the default regime at $N=1$ the two components differ by $1.4\%$ ($\epsTrot/\epsDLL=0.99$), and in the strong-damping regime at $N=2$ and $N=3$ the truncation error is the larger of the two ($\epsTrot/\epsDLL = 0.93$ and $0.60$); Trotter discretization dominates over most of the scanned range but not uniformly, and the damping strength sets which component dominates. In the weak-damping limit the truncation error is smallest ($2.55$--$3.0\times10^{-4}$), a factor of $20$--$30$ below the Trotter component, while in the strong-damping limit it grows past it. This trend is consistent with the jump couplings $\sqrt{2\gamma_k\Dt}\,c_k$ in the D-L-L generator (Eq.~\eqref{eq:gen-first-order}), which scale the collision channels and hence the accumulated truncation error. In the strong-damping $N=1$ configuration the two deviations carry opposite signs at the node where the total is largest, so $\epstotal=2.31\times10^{-3}$ is smaller than both $\epsTrot=7.44\times10^{-3}$ and $\epsDLL=5.33\times10^{-3}$; the same happens at $N=2$, where $\epstotal=2.25\times10^{-3}$ lies below both components. We quote the components separately for this reason: $\epstotal$ understates whichever component dominates at a given time, and no physical mechanism should be attached to the ratio $(\epsTrot+\epsDLL)/\epstotal$.

\subsection{Resource--Accuracy Analysis}
\label{sec:pareto}

We define the combined resource--accuracy metric $\Pi = \epstotal \times C_{\mathrm{CNOT}} \times n_{\mathrm{steps}}$, where lower $\Pi$ indicates better combined resource--accuracy efficiency.

\begin{table}[htbp]
\caption{Combined resource--accuracy metric for $N = 1, 2, 3$ at $T = 1.0$, $\Dt = 0.2$ ($m=1$, ancilla-reset); the $m{=}2$ Pauli-term counts are for the subspace-separated encoding of Sec.~\ref{sec:subspace-encoding}. $\Pi = \varepsilon_{\mathrm{total}} \times \text{CNOT/step} \times n_{\mathrm{steps}}$ (max-norm error times per-step CNOT count times step count). Lower $\Pi$ indicates better combined resource--accuracy efficiency.}
\label{tab:pareto}
\begin{center}
\begin{tabular}{cccccc}
\toprule
$N$ & $m{=}1$ terms & $m{=}2$ terms & CNOT/step & $\epstotal$ & $\Pi$ \\
\midrule
1 & 9  & 27   & 28  & $3.50 \times 10^{-3}$ & \textbf{0.49} \\
2 & 31 & 831  & 164 & $7.47 \times 10^{-3}$ & 6.12 \\
3 & 43 & 3583 & 244 & $9.38 \times 10^{-3}$ & 11.4 \\
\bottomrule
\end{tabular}
\end{center}
\end{table}

$N=1$ achieves the best combined metric ($\Pi = 0.49$) (Table~\ref{tab:pareto}). The $N=3$ configuration, while achieving comparable accuracy, incurs a $23\times$ metric penalty ($\Pi = 11.4$ versus $0.49$), driven jointly by the growth of CNOT gates with Pauli-term count and the larger total error. This is a scalar resource--accuracy heuristic evaluated at a single $(T,\Dt)$ point rather than a full Pareto frontier.

\begin{figure}[htbp]
\centering
\PaperFig{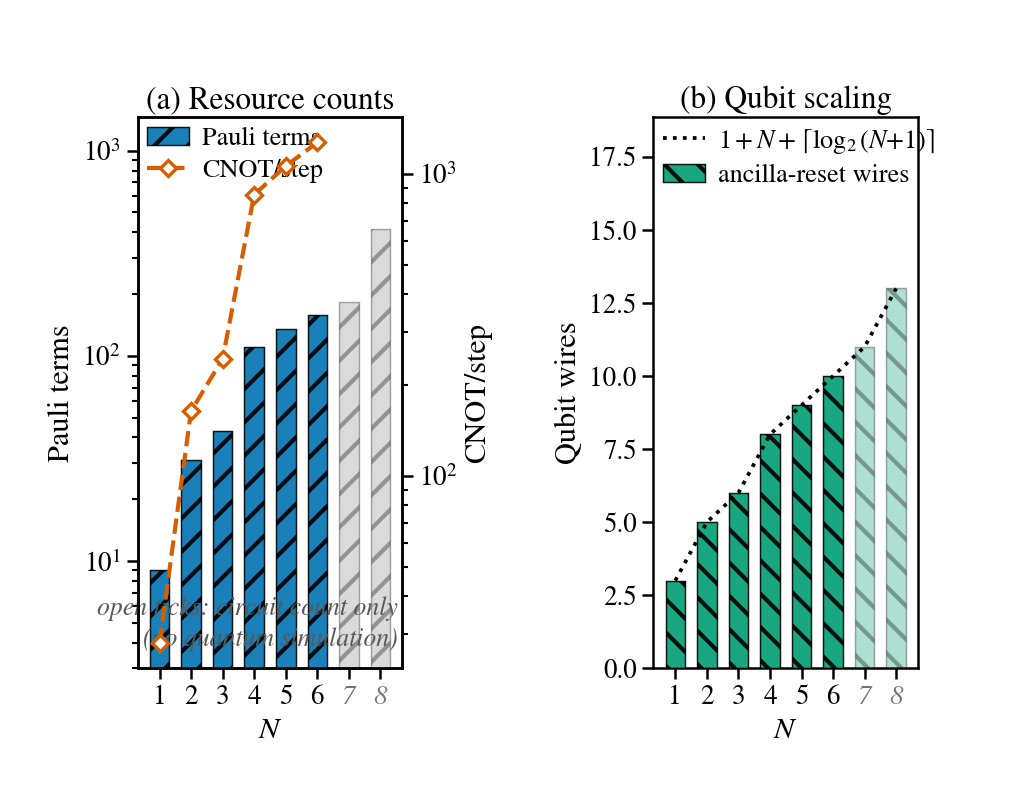}
\caption{Resource scaling for $N{=}1$--$8$ ($m=1$, ancilla-reset, $T{=}1.0$, $\Dt{=}0.2$). (a) Pauli terms (bars) and CNOT/step (diamonds, $N\le6$; the $N=7,8$ counts are listed in Table~\ref{tab:n-scaling}). (b) Ancilla-reset wire count $1{+}N{+}\lceil\log_2(N{+}1)\rceil$ (Table~\ref{tab:n-scaling}). CNOT counts exclude ancilla reset, state preparation, and measurement.}
\label{fig:resource-scaling}
\end{figure}

The CNOT counts reported here and in Table~\ref{tab:n-scaling} are measured on the constructed CNOT-ladder Qiskit circuits (Fig.~\ref{fig:resource-scaling}), consistent with the CNOT ladder decomposition of $k$-qubit Pauli rotations: $2(k-1)$ CNOT per term, doubled for Strang splitting, yielding the upper bound $\mathrm{CNOT} = 2\sum_{\substack{\text{terms}\\k\ge 2}} 2(k-1)$. The counts include only the entangling gates needed for Pauli rotation ladders and explicitly \emph{exclude} ancilla reset, state preparation, and measurement. Pauli term counts are the exact counts of the implemented generator; no approximate Pauli consolidation is used.

\subsection{Scaling Analysis: \texorpdfstring{$N=1$--$8$}{N=1-8}}
\label{sec:scalability}

A key advantage of the ancilla-reset collision model is that the qubit count is independent of evolution time: $Q_{\mathrm{reset}} = 1 + N + a$ with $a = \lceil\log_2(N+1)\rceil$ ancilla qubits for $m=1$ (the first-order subspace of Sec.~\ref{sec:subspace-encoding}), where $N$ counts one qubit per mode in the hardcore encoding (a $\dtrunc$-level mode costs $\lceil\log_2\dtrunc\rceil$ qubits; see Sec.~\ref{sec:truncation}). This enables systematic exploration of the full $N$-scaling regime, beyond the qubit-budget barriers that constrained prior approaches. The scaling study therefore falls into two groups: a complete three-way ancilla-reset validation for $N=1$--$6$, and a classical-only validation (Pauli decomposition together with exact-dilated vs.\ classical reference) for $N=7$ and $N=8$, where the generator dimension reaches $8192\times8192$. For $N=6$, the Qiskit density-matrix simulation (matrix size $1024\times1024$) remains tractable at $\sim$3~min runtime, while $N\ge7$ exceeds practical limits.

\begin{table}[htbp]
\caption{Complete $N$-scaling resource table ($m=1$, $T=1.0$, $\Dt=0.2$). Rows $N=1$--$6$: complete three-way ancilla-reset validation; rows $N=7,8$: classical-only validation. Error components follow the exact-dilated separation of Sec.~\ref{sec:accuracy}; all error entries are max norms over the collision times $t_n=n\Dt$ (six of them here). $\epsTrot$/$\epstotal$ are unavailable for $N\ge7$ (Qiskit density-matrix prohibitive). CNOT/step measured on the constructed CNOT-ladder circuits. The classical reference is available both as a matrix exponential and as an independent ODE solution for $N\le6$, where the two agree to $\sim10^{-11}$; for $N=7,8$ the dense Liouvillian of the classical reference is too large to exponentiate, so those two $\epsDLL$ entries use a matrix-free ODE solution of the same Lindblad equation as the classical reference.}
\label{tab:n-scaling}
\begin{center}
{\footnotesize\setlength{\tabcolsep}{2pt}%
\begin{tabular}{ccccccc}
\toprule
$N$ & Qubits & Terms & CNOT & $\epsTrot$ & $\epsDLL$ & $\epstotal$ \\
\midrule
1 & 3  & 9    & 28   & $2.24\times10^{-3}$ & $2.28\times10^{-3}$ & $3.50\times10^{-3}$ \\
2 & 5  & 31   & 164  & $6.14\times10^{-3}$ & $2.65\times10^{-3}$ & $7.47\times10^{-3}$ \\
3 & 6  & 43   & 244  & $7.88\times10^{-3}$ & $2.75\times10^{-3}$ & $9.38\times10^{-3}$ \\
4 & 8  & 111  & 852  & $8.40\times10^{-3}$ & $2.74\times10^{-3}$ & $1.01\times10^{-2}$ \\
5 & 9  & 135  & 1060 & $8.51\times10^{-3}$ & $2.68\times10^{-3}$ & $1.09\times10^{-2}$ \\
6 & 10 & 159  & 1268 & $8.91\times10^{-3}$ & $2.62\times10^{-3}$ & $1.13\times10^{-2}$ \\
7 & 11 & 183  & 1492 & ---  & $2.57\times10^{-3}$ & --- \\
8 & 13 & 415  & 4196 & ---  & $2.53\times10^{-3}$ & --- \\
\bottomrule
\end{tabular}}
\begin{tablenotes}
\item Generator dimension $\dim(\Gen)=2^{1+N+a}$ ranges from 8 to 8192. What limits the circuit emulation to $N\le6$ is the dense $2^{q}\times2^{q}$ Qiskit density matrix ($q=1+N+a$), not the generator, which is exponentiated directly up to $N=8$; for $N=7,8$ the dense Liouvillian of the classical reference is the object that becomes too large.
\item Error entries are max norms over the collision times $t_n=n\Dt$, so every entry in a row is sampled on the same six points and the rows are directly comparable; the residual triangle-inequality slack is quoted with the error-decomposition table in Sec.~\ref{sec:accuracy}.
\end{tablenotes}
\end{center}
\end{table}

\begin{figure}[htbp]
\centering
\PaperFig{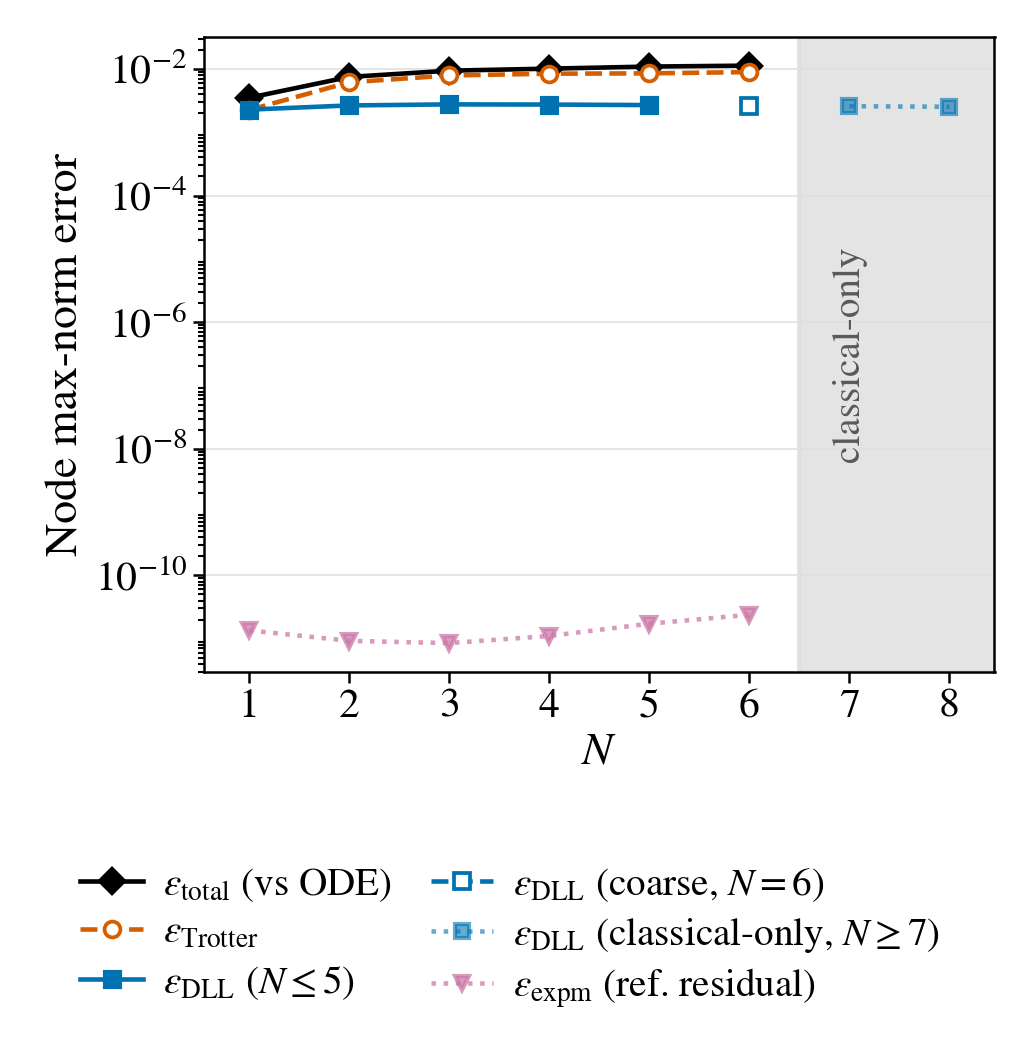}
\caption{Error decomposition vs $N$ ($m=1$, ancilla-reset, $T{=}1.0$, $\Dt{=}0.2$): $\epstotal$ (circuit-validated), $\epsTrot$, $\epsDLL$, and $\varepsilon_{\mathrm{expm}}$ (dotted). All points are evaluated at the collision times. The $N{=}6$ point is drawn with an open symbol because its reference grid collapses onto the collision times, so the stored reference trajectory is shorter there than for $N\le5$. $N\ge7$ points are dimmed (classical-only, no circuit run). Gray region: $N\ge7$.}
\label{fig:error-scaling}
\end{figure}

\paragraph{Scaling bottlenecks.}
Three computational bottlenecks determine the accessible $N$ range, each with a distinct onset. (i) Qiskit density-matrix simulation (a $2^{q}\times 2^{q}$ matrix with $q = 1+N+a$ qubits) is the earliest wall: $q=10$ at $N=6$ (matrix size $1024\times1024$, $\sim$3~min runtime) is tractable but $q\ge 11$ at $N\ge 7$ (matrix size $2048\times2048$ and larger) enters prohibitive territory. (ii) Exact-dilated $\exp(-i\Gen)$ hard-codes an upper limit at $\Gen$-dimension $8192$ (13 total qubits), which is reached at $N=8$. (iii) CNOT gate count grows from 1060 CNOT/step at $N=5$ to 4196 at $N=8$ (Table~\ref{tab:n-scaling})---a ${\sim}4.0\times$ increase over this range that remains polynomial rather than exponential. The ancilla-reset protocol ensures that $Q_{\mathrm{reset}} = O(N)$ is never the limiting factor; the practical wall is the classical simulation of the quantum circuit (Qiskit statevector/density-matrix) and the gate-count growth, not the qubit budget.

\paragraph{Reliability of the exact-dilated reference.}
The exact-dilated trajectory is obtained by exponentiating the generator directly, and its numerical reliability is checked by the residual against an independent ODE solution of the same Lindblad equation, $\varepsilon_{\mathrm{expm}}=\max_t|\langle\sigma_z\rangle_{\mathrm{expm}}-\langle\sigma_z\rangle_{\mathrm{ODE}}|$, which stays at the $10^{-11}$ level for $N\le6$ (Fig.~\ref{fig:error-scaling}, dotted curve). For $N=7,8$ the exact-dilated generator ($\dim\Gen=2048$ and $8192$) is still exponentiated directly; what becomes intractable is the dense Liouvillian of the classical reference ($d^2=2^{2(1+N)}\ge65536$), so those two $\epsDLL$ entries use the matrix-free ODE solution of the same Lindblad equation as the classical reference.

\subsection{Finite-Shot Analysis}
\label{sec:finite-shot}

To assess the practical precision floor, we performed finite-shot simulations for $N=1,2,3$ ($m=1$, $T=1.0$, $\Dt=0.2$) with shots $\in \{10^2, 10^3, 10^4\}$, repeated 10 times for error bars; the simulator seed of each repetition is fixed to its repetition index, so the quoted statistics are exactly reproducible.

\begin{table}[htbp]
\caption{Finite-shot analysis: total measured error $\varepsilon_{\mathrm{shot}}=\max_n|z_{\mathrm{shot}}(t_n)-z_{\mathrm{ODE}}(t_n)|$ (includes shot noise and algorithmic error; $m=1$, $T=1.0$, $\Dt=0.2$), quoted as mean $\pm$ std over 10 repetitions (population std). Both $\varepsilon_{\mathrm{shot}}$ and the noiseless algorithmic limit are evaluated at the collision times $t_n=n\Dt$, where the collision model is defined. That limit, written $\varepsilon_{\mathrm{alg}}$, is $3.50\times10^{-3}$, $7.47\times10^{-3}$ and $9.38\times10^{-3}$ for $N=1,2,3$---the same quantity as $\epstotal$ in Table~\ref{tab:total-error}. $\varepsilon_{\mathrm{noise}}=\sqrt{\varepsilon_{\mathrm{shot}}^2-\varepsilon_{\mathrm{alg}}^2}$ is the shot-noise contribution obtained by combining the two independent sources in quadrature.}
\label{tab:finite-shot}
\begin{center}
{\scriptsize\setlength{\tabcolsep}{2pt}%
\begin{tabular}{cccccc}
\toprule
$N$ & Shots & $\varepsilon_{\mathrm{shot}}$ & $\varepsilon_{\mathrm{shot}}/\varepsilon_{\mathrm{alg}}$ & $\varepsilon_{\mathrm{noise}}$ & $\varepsilon_{\mathrm{noise}}/\varepsilon_{\mathrm{alg}}$ \\
\midrule
1 & $10^2$ & $(9.11 \pm 3.15)\times10^{-2}$ & 26.1$\times$ & $9.11\times10^{-2}$ & 26.0$\times$ \\
1 & $10^3$ & $(2.19 \pm 1.02)\times10^{-2}$ & 6.3$\times$ & $2.16\times10^{-2}$ & 6.2$\times$ \\
1 & $10^4$ & $(8.44 \pm 3.08)\times10^{-3}$ & 2.4$\times$ & $7.68\times10^{-3}$ & 2.2$\times$ \\
\midrule
2 & $10^2$ & $(1.08 \pm 0.60)\times10^{-1}$ & 14.5$\times$ & $1.08\times10^{-1}$ & 14.5$\times$ \\
2 & $10^3$ & $(3.53 \pm 1.28)\times10^{-2}$ & 4.7$\times$ & $3.45\times10^{-2}$ & 4.6$\times$ \\
2 & $10^4$ & $(1.34 \pm 0.52)\times10^{-2}$ & 1.8$\times$ & $1.11\times10^{-2}$ & 1.5$\times$ \\
\midrule
3 & $10^2$ & $(1.12 \pm 0.41)\times10^{-1}$ & 12.0$\times$ & $1.12\times10^{-1}$ & 11.9$\times$ \\
3 & $10^3$ & $(3.37 \pm 1.10)\times10^{-2}$ & 3.6$\times$ & $3.24\times10^{-2}$ & 3.5$\times$ \\
3 & $10^4$ & $(1.69 \pm 0.47)\times10^{-2}$ & 1.8$\times$ & $1.40\times10^{-2}$ & 1.5$\times$ \\
\bottomrule
\end{tabular}}
\end{center}
\end{table}

\begin{figure}[htbp]
\centering
\PaperFig{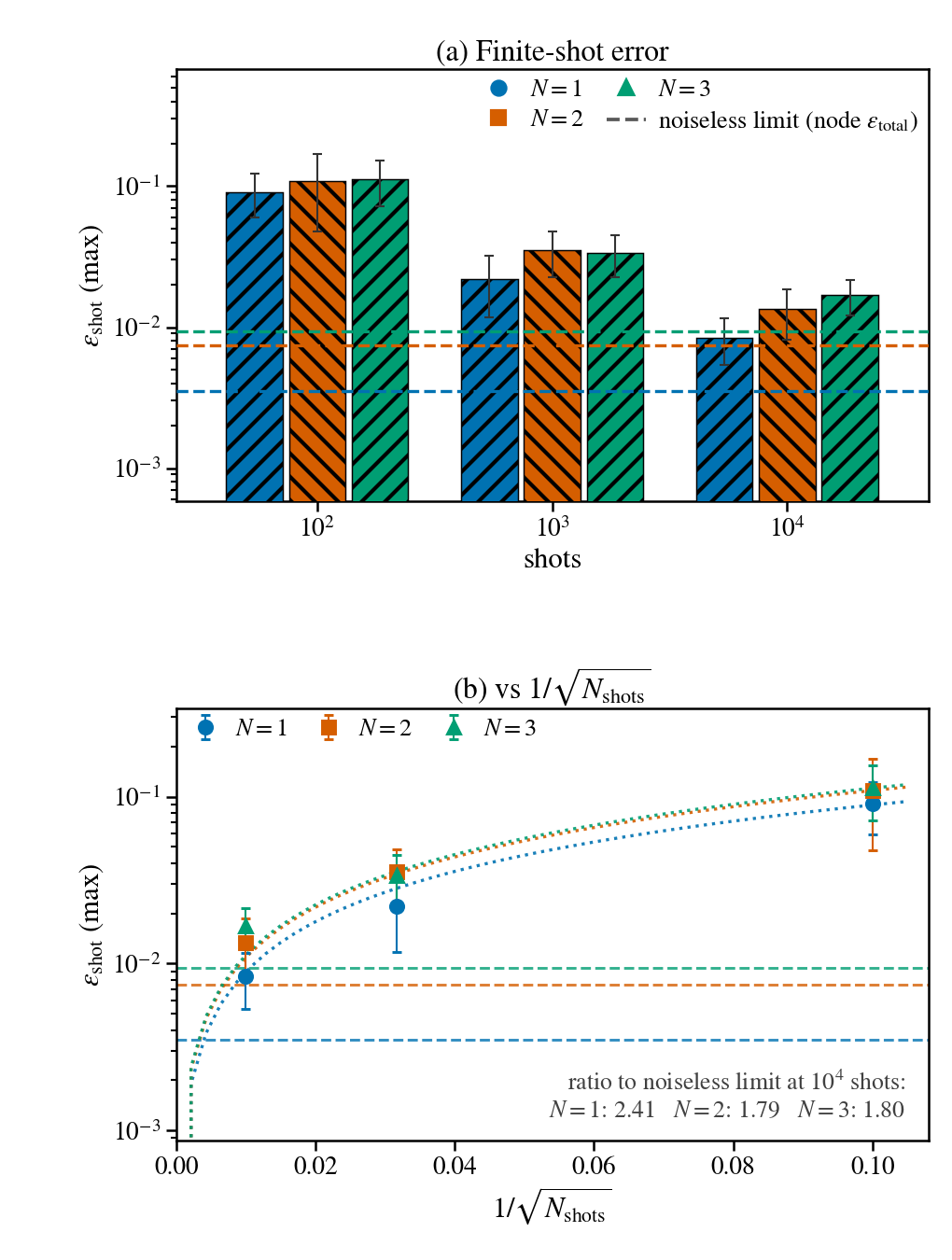}
\caption{Finite-shot analysis ($m{=}1$, $T{=}1.0$, $\Dt{=}0.2$), all quantities evaluated at the collision times. (a) $\varepsilon_{\mathrm{shot}}$ (mean $\pm$ std, 10 repetitions) vs.\ shots; dashed lines mark the noiseless algorithmic limit $\epstotal$ of Table~\ref{tab:total-error} for the same $N$. (b) Total measured error vs.\ $1/\sqrt{N_{\mathrm{shots}}}$; at $10^4$ shots it exceeds the noiseless limit by $1.8$--$2.4\times$.}
\label{fig:finite-shots}
\end{figure}

At $10^2$--$10^3$ shots, measurement noise dominates the algorithmic error by $3.6$--$26\times$. At $10^4$ shots the total measured error still exceeds the noiseless algorithmic limit by $1.8$--$2.4\times$; decomposing it in quadrature, the shot-noise contribution alone is $1.5$--$2.2\times$ the algorithmic error, so $10^4$ shots does not yet reach the algorithmic floor. Since shot noise scales as $n_{\mathrm{shots}}^{-1/2}$, parity in this configuration requires $2$--$5\times10^4$ shots (Fig.~\ref{fig:finite-shots}).

\subsection{Supplementary Validation: Initial States, Observables, and Non-Diagonal \texorpdfstring{$\Gamma$}{Gamma}}
\label{sec:supplementary}

The error analysis in Sec.~\ref{sec:accuracy}--\ref{sec:finite-shot} is restricted to the initial state $\ket{1}_S\otimes\ket{0}_M$ and the observable $\langle\sigma_z\rangle$ with diagonal $\Gamma$ (multi-Lorentzian BCFs). To assess whether the D-L-L truncation error remains comparable across other physically relevant choices, we performed additional exact-dilated vs.\ classical two-way comparisons at $T=1.0$, $\Dt=0.2$, $m=1$ using the same error decomposition methodology.

\textbf{Different initial state.} For the ground-state initial condition $\ket{0}_S\otimes\ket{0}_M$, the D-L-L truncation error is $\epsDLL = 8.13\times10^{-3}$ at $N=1$ and $9.89\times10^{-3}$ at $N=2$, versus $2.28\times10^{-3}$ and $2.65\times10^{-3}$ for the default $\ket{1}$ case (Table~\ref{tab:param-sensitivity}). The $3.6$--$3.7\times$ larger $\epsDLL$ for the ground state shows that the truncation error is initial-state dependent. This comparison is exact-dilated versus classical only, so it bounds $\epsDLL$ alone and does not by itself establish which component dominates at this initial state.

\textbf{Different observable.} For the superposition initial state $\ket{+}_S\otimes\ket{0}_M$ with $\ket{+}=(\ket{0}+\ket{1})/\sqrt{2}$, both $\langle\sigma_x\rangle$ and $\langle\sigma_z\rangle$ evolve nontrivially. At $N=1$, $\epsDLL=0.82\times10^{-3}$ for $\langle\sigma_x\rangle$ and $3.44\times10^{-3}$ for $\langle\sigma_z\rangle$; the $\langle\sigma_x\rangle$ value is below the default $\ket{1}$ case ($2.28\times10^{-3}$) while the $\langle\sigma_z\rangle$ value is above it, so the observable---not only the state---sets the size of the truncation error, and no single ordering holds across observables.

\textbf{Non-diagonal $\Gamma$.} For the off-diagonal $\Gamma$ case ($N=2$, $\Gamma_{11}=0.3$, $\Gamma_{22}=0.15$, $\Gamma_{12}=\Gamma_{21}=0.08$), which introduces cross-mode coherent hopping, the D-L-L truncation error is $\epsDLL=2.89\times10^{-3}$, comparable to the diagonal $\Gamma$ result at $N=2$ ($2.65\times10^{-3}$); among the $\Gamma$-structure comparisons this is the largest deviation, a factor of $1.1$, whereas the initial-state and observable comparisons above are larger. This indicates that the D-L-L embedding handles the non-diagonal dissipative structure comparably, with the full three-way circuit validation for this case left to the general extension discussed in Sec.~\ref{sec:limitations}.

These supplementary results---summarized in Table~\ref{tab:supplementary}---show that the D-L-L truncation error stays in the $0.8$--$9.9\times10^{-3}$ range across different initial states, observables, and $\Gamma$ structures, with the largest value occurring for the ground-state initial condition. All three comparisons are exact-dilated versus classical, so they bound $\epsDLL$ only; separating the Trotter component requires a circuit run, which we do not attempt for these cases.

\begin{table}[htbp]
\caption{Supplementary D-L-L truncation error results ($m=1$, $T=1.0$, $\Dt=0.2$, exact-dilated vs.\ classical). All entries are max norms over the collision times $t_n=n\Dt$ (six of them here), on the same convention as the tables in Sec.~\ref{sec:accuracy}; the ``main text'' rows repeat the corresponding entries of Table~\ref{tab:param-sensitivity} so that the comparisons below are like-for-like. All cases are two-way (exact-dilated vs.\ classical) and therefore bound $\epsDLL$ only.}
\label{tab:supplementary}
\begin{center}
{\footnotesize\setlength{\tabcolsep}{1.5pt}%
\begin{tabular}{lccccc}
\toprule
Case & $N$ & State & Observable & $\Gamma$ & $\epsDLL$ \\
\midrule
Main text & 1 & $\ket{1}$ & $\langle\sigma_z\rangle$ & diagonal & $2.28\times10^{-3}$ \\
Main text & 2 & $\ket{1}$ & $\langle\sigma_z\rangle$ & diagonal & $2.65\times10^{-3}$ \\
\midrule
Ground state & 1 & $\ket{0}$ & $\langle\sigma_z\rangle$ & diagonal & $8.13\times10^{-3}$ \\
Ground state & 2 & $\ket{0}$ & $\langle\sigma_z\rangle$ & diagonal & $9.89\times10^{-3}$ \\
\midrule
Superposition & 1 & $\ket{+}$ & $\langle\sigma_x\rangle$ & diagonal & $0.82\times10^{-3}$ \\
Superposition & 1 & $\ket{+}$ & $\langle\sigma_z\rangle$ & diagonal & $3.44\times10^{-3}$ \\
\midrule
Non-diagonal $\Gamma$ & 2 & $\ket{1}$ & $\langle\sigma_z\rangle$ & off-diagonal & $2.89\times10^{-3}$ \\
\bottomrule
\end{tabular}}
\end{center}
\end{table}

%% ======================================================================
%%  5. LIMITATIONS AND FUTURE WORK
%% ======================================================================
\section{Limitations and Future Work}
\label{sec:limitations}

\textbf{Validated instance class.} The $\Gamma$-diagonalization applies to any Hermitian $\Gamma$, and the coupled-Lindblad construction is not restricted to Lorentzian baths. The complete three-way circuit validation presented here is carried out for the diagonal-$\Gamma$, multi-Lorentzian family, for which the BCF is reproduced exactly and the error decomposition is free of fitting noise. Two direct checks support the wider construction: a supplementary exact-dilated vs.\ classical comparison for a non-diagonal $\Gamma$ ($N=2$, Table~\ref{tab:supplementary}) yields $\epsDLL=2.89\times10^{-3}$, comparable to the diagonal results, and the $\Gamma$-diagonalization is an exact unitary rotation preserving the BCF and the reduced dynamics on $[0,T]$. Non-diagonal $\Gamma$ additionally produces cross-mode coherent hopping terms and a larger Pauli term count, and non-exponential BCFs require numerical fitting with its own error floor. \emph{Future direction:} extend the three-way pipeline to non-diagonal $\Gamma$ (with a group-theoretic Pauli decomposition for the cross-mode algebra) and to fitted spectral densities such as Ohmic, using the SDP route of Eq.~\eqref{eq:sdp}.

\textbf{Validated to $N=8$ in two regimes.} Complete three-way ancilla-reset circuit validation reaches $N=6$; classical-only scaling of the generator (Pauli decomposition $+$ exact-dilated) extends to $N=8$, limited by the exact-dilated generator boundary at $\Gen$ dimension $8192$. \emph{Future direction:} optimized matrix-exponentiation algorithms to extend the exact-dilated reference beyond $N=8$; tensor-network backends to push the quantum circuit wall beyond $N=6$.

\textbf{Single initial state and observable.} The main three-way validation uses only the initial state $\ket{1}_S\otimes\ket{0}_M$ and the observable $\langle\sigma_z\rangle$. Supplementary exact-dilated vs.\ classical comparisons (Table~\ref{tab:supplementary}) confirm that the D-L-L truncation error stays in the $0.8$--$9.9\times10^{-3}$ range for the ground state $\ket{0}_S$, the superposition state $\ket{+}_S$, and the observable $\langle\sigma_x\rangle$. While this provides initial evidence of robustness, it does not guarantee accuracy for all initial states or observables. \emph{Future direction:} extend the full three-way validation to a representative set of initial states and observables.

\textbf{Finite-sampling precision floor.} At $10^4$ shots, the total measured error (shot noise plus algorithmic error) exceeds the noiseless algorithmic limit by $1.8$--$2.4\times$ (Table~\ref{tab:finite-shot}); combining the two independent sources in quadrature, the measurement-noise contribution alone is $1.5$--$2.2\times$ the algorithmic error. Shot noise therefore still dominates at the largest shot count studied, and since it scales as $n_{\mathrm{shots}}^{-1/2}$, reaching parity requires $2$--$5\times10^4$ shots in this configuration. \emph{Future direction:} implement error mitigation (ZNE, PEC).

\textbf{Hardcore boson truncation.} The main-text circuits encode pseudomodes with a single qubit each ($\dtrunc = 2$, $\sigma^-$ mapping). As shown in Sec.~\ref{sec:truncation}, this is a controlled but \emph{non-negligible} model approximation: the converged bosonic occupations are $\max\langle b_k^\dagger b_k\rangle \approx 0.11$--$0.13$ in the default regime, $\approx 0.18$--$0.20$ in the weak-damping regime (all $\gamma_k\times0.1$), and $\approx 0.05$--$0.06$ in the strong-damping regime (all $\gamma_k\times3$). Because a hardcore mode cannot be occupied twice, the truncated model saturates below these values ($0.09$--$0.10$, $0.13$--$0.15$, and $0.05$ respectively) and its observable deviates from the converged reference by $\epsTrunc(2) = 1.5$--$3.1\times10^{-2}$ for $N=1$--$3$ at $T{=}1.0$, with the $N=4$--$6$ estimates, resting on an unconverged reference, at the same $10^{-2}$ level---larger than the total algorithmic error $\epstotal$ of the same configurations by factors of $7.1$, $3.1$ and $2.2$ at $N=1,2,3$ in the default regime ($5.3$ at $N=1$ under weak damping). The classical reference, exact-dilated trajectory, and Trotter circuit all use the same hardcore-mapped jump operators $c_k=\sum_l V_{kl}\sigma_l^-$, so the truncation error cancels in the error \emph{differences}
($\epsTrot$, $\epsDLL$) and in $\epstotal$ as well, all three being
differences between trajectories of the same truncated model. They are
therefore clean algorithmic measures, and $\epstotal$ is the total
algorithmic error of the hardcore model rather than its distance from the
converged bosonic dynamics. All main-text trajectories should be read as hardcore-model results. The error is governed by the top-level population $\ptop$ of Eq.~\eqref{eq:ptop}, not by the mean occupation, and falls by one to two orders of magnitude per added level: at $\dtrunc{=}3$ it is already $3.3\times10^{-4}$--$1.9\times10^{-3}$ over the nine configurations, and at $\dtrunc{=}4$ it is below $10^{-4}$. \emph{Future direction:} re-encode each mode in $\lceil\log_2\dtrunc\rceil$ qubits ($\dtrunc{=}4$, i.e.\ two qubits per mode, reduces the truncation error by roughly three orders of magnitude at twice the register width) and carry the resulting register through the ancilla-reset pipeline; the classical reference would grow from $2\cdot2^N$ to $2\dtrunc^N$ dimensions.

\textbf{Scope and outlook.} Several further extensions follow directly from the present scope. The pseudomodes are initialized in vacuum, so thermal baths require thermal state preparation for the modes; the protocol's mid-circuit reset operations carry finite fidelity and cross-talk on current hardware, whose characterization on target platforms is a natural next step; the Trotter analysis uses the pairwise-commutator diagnostic of Eq.~\eqref{eq:trotter-proxy} as a proxy for the error trend, which can be replaced by rigorous nested-commutator bounds via commutator-scaling~\cite{Childs2021Trotter} and commutant-decomposition~\cite{CommutantDecomp2025} techniques; and a head-to-head comparison against fault-tolerant Lindblad simulation algorithms in gate count, qubit count, and achievable precision would sharpen the resource picture further.

%% ======================================================================
%%  6. CONCLUSION
%% ======================================================================
\section{Conclusion}
\label{sec:conclusion}

We have presented a gate-model quantum solver for non-Markovian open quantum system dynamics that integrates the HPCL coupled-Lindblad pseudomode framework~\cite{huang2026coupled} with the D-L-L collision-model embedding~\cite{ding2024simulating} via ancilla reset at each time step.

Three implementation elements enter the construction. The \emph{ancilla-reset collision model} (Sec.~\ref{sec:ancilla-reset}) realizes the D-L-L framework on gate-model hardware using mid-circuit qubit reset, keeping the ancilla qubit overhead independent of the number of time steps. The \emph{subspace-separated encoding} (Sec.~\ref{sec:subspace-encoding}) keeps the first-order channel projectors on a fixed set of ancilla qubits, at the cost of two extra ancilla qubits at $N=2,3$. The \emph{analytical Pauli decomposition} (Sec.~\ref{sec:pauli-decomposition}) reduces classical preprocessing from $O(4^n)$ to $O(N^3)$ for $m=1$.

\paragraph{Key findings.}
At $T=1.0$, $\Dt=0.2$, $m=1$, the Trotter discretization exceeds the D-L-L truncation in six of the nine damping configurations ($2.3$--$2.9\times$ at default damping for $N\ge2$, $22$--$31\times$ under weak damping, and $1.4\times$ for $N=1$ under strong damping), whereas at default damping the two nearly coincide at $N=1$ ($0.99\times$, a $1.4\%$ difference) and under strong damping the D-L-L truncation takes over for $N\ge2$ ($0.60$--$0.93\times$). A comparison with the partial second-order channel set $S_2^{\mathrm{partial}}$ ($m{=}2$) shows that $m{=}2$ leaves $\epsTrot$ essentially unchanged at $T=2.0,\Dt=0.2$ (a $\le1\%$ decrease) but increases $\epsDLL$ by $2.2$--$2.6\times$; the $m{=}2/m{=}1$ total-error ratios are $0.45$, $0.63$, and $0.70$ at $N=1,2,3$ ($T=2.0$); because $\epstotal$ is the maximum of a pointwise sum, attained in every row at a collision time at which neither component is separately maximal, this is not evidence that either source is reduced. The error decomposition together with the much larger $m{=}2$ Pauli-term count ($831$ and $3583$ at $N=2,3$, versus $31$ and $43$ for $m{=}1$) therefore identifies $m=1$ as the resource-efficient truncation order for $N\ge2$. Using multi-Lorentzian BCFs (zero exponential-fit error for the pseudomode BCF), the solver achieves $\epstotal = 3.50$--$11.3 \times 10^{-3}$ across $N=1$--$6$ at $T=1.0$ with $m=1$, and scaling analysis extends to $N=8$. Long-time evolution to $T=10.0$ reveals a bounded Trotter error whose maximum is set during the initial transient ($t_n = 1.2$--$1.8$), while the cumulative deviation keeps growing (sublinearly in the late-time window, while over the full scan it grows faster than $T$ at $N=1$ and essentially linearly at $N=3$), so a long run should be budgeted by the node sum rather than by the maximum.

These are errors of the circuit \emph{relative to the truncated pseudomode model}. Because each mode is encoded in a single qubit, the hardcore mapping itself is an approximation that the bath correlation function cannot certify: it constrains only the single-excitation sector, which every local dimension reproduces identically. Quantifying it directly (Sec.~\ref{sec:truncation}) shows a hardcore truncation error of $1.5$--$3.1\times10^{-2}$ at $T{=}1.0$ for $N\le3$---larger than $\epstotal$ by $2.2$--$7.1\times$ in the default regime---with the population of the highest retained level, not the mean occupation, as the controlling parameter. Two qubits per mode ($\dtrunc{=}4$) reduce this error below $10^{-4}$ at $T{=}1.0$ for every $N\le3$ configuration, where the reference is converged, at twice the mode-register width; a $\dtrunc$-level encoding costs $\lceil\log_2\dtrunc\rceil$ qubits per mode and leaves the ancilla-reset structure of the solver unchanged.

\paragraph{Scaling behavior.}
A systematic $N=1$--$8$ scaling study (Sec.~\ref{sec:scalability}) reveals two distinct bottlenecks. Complete three-way ancilla-reset validation reaches $N=6$, limited by the Qiskit density-matrix size $2^{q}\times2^{q}$ rather than by qubit budget. Classical-only scaling of the generator (Pauli decomposition $+$ exact-dilated) extends to $N=8$, at the exact-dilated generator bound $\Gen$ dimension $8192$. The ancilla-reset protocol's $O(N)$ qubit overhead is never the limiting factor---the practical walls are classical simulation memory and gate-count growth---confirming that ancilla reset keeps the qubit count constant in the number of steps.

\paragraph{Outlook.}
The ancilla-reset collision model provides a concrete circuit-level route toward D-L-L-based open quantum system simulation on gate-model hardware, and the error decomposition developed here identifies the quantities that a hardware implementation would have to monitor. Every result in this work is obtained with an ideal circuit simulator; demonstrating the protocol on physical hardware, where reset fidelity and cross-talk enter, remains open.

%% ======================================================================
%%  APPENDIX: SYMBOL TABLE
%% ======================================================================
\clearpage
\appendix
\section{Symbol Table}

\begin{center}
{\scriptsize\setlength{\tabcolsep}{3pt}%
\begin{tabular}{@{}l p{0.68\columnwidth}@{}}
\toprule
Symbol & Meaning \\
\midrule
$N$ & Number of pseudomodes \\
$n_{\mathrm{steps}}$ & Number of time steps \\
$\Dt$ & Time step size \\
$T = n_{\mathrm{steps}} \cdot \Dt$ & Total evolution time \\
$m$ & D-L-L truncation order ($m=1$ or $m=2$) \\
$\HC_S$ & System Hilbert space \\
$\HCM$ & Pseudomode (auxiliary) Hilbert space \\
$\HCSM = \HC_S \otimes \HCM$ & System-plus-pseudomodes Hilbert space \\
$\HCanc$ & Collision ancilla Hilbert space (D-L-L) \\
$a_{\mathrm{first}}, a_{\mathrm{second}}$ & Subspace ancilla qubit counts \\
$a_{\mathrm{total}}$ & Total ancilla qubits per step (subspace encoding) \\
$C(t)$ & Bath correlation function \\
$K = H - i\Gamma$ & Coupled Lindblad generator matrix \\
$\Gen^{(m)}$ & Dilated generator at D-L-L truncation order $m$ \\
$\DIL$ & D-L-L dilated Hamiltonian (evolved for time $\sqrt{\Dt}$) \\
$\epsTrot$ & Trotter discretization error of the quantum circuit \\
$\epsDLL$ & D-L-L truncation error (exact-dilated vs.\ classical reference) \\
$\epstotal$ & Total quantum-classical error in $\langle\sigma_z\rangle$ (truncated model) \\
$\dtrunc$ & Local Fock-space dimension per pseudomode (main text: $\dtrunc=2$, hardcore) \\
$b^{(\dtrunc)}$ & Truncated boson annihilation operator, Eq.~\eqref{eq:truncated-boson} \\
$\ptop$ & Top-level population, Eq.~\eqref{eq:ptop} \\
$\epsTrunc(\dtrunc)$ & Boson Fock-space truncation error (Eq.~\eqref{eq:eps-trunc}) \\
$\mathcal{S}$ & Weighted pairwise commutator sum \\
$S_1$ & First-order D-L-L channel set \\
$S_2^{\mathrm{partial}}$ & Implemented partial second-order D-L-L channel set \\
$n_{\mathrm{effective}}$ & Number of $\Dt$ points above the noise floor in a convergence fit \\
$C_{\mathrm{L}}(t)$ & Multi-Lorentzian BCF \\
$J_{\mathrm{L}}(\omega)$ & Full-axis Lorentzian spectral density \\
$\varepsilon_{\mathrm{shot}}$ & Finite-shot total measured error \\
$\varepsilon_{\mathrm{noise}}$ & Shot-noise contribution, Table~\ref{tab:finite-shot} \\
$\varepsilon_{\mathrm{alg}}$ & Noiseless algorithmic error, equal to $\epstotal$ \\
$C_{\mathrm{DLL}}$ & D-L-L truncation error constant (Eq.~\eqref{eq:dll-bound}) \\
$L_j$ & Lindblad jump operator ($L_k=\sqrt{2\gamma_k}c_k$) \\
$c_k$ & Rotated jump operator ($c_k = \sum_l V_{kl} \sigma_l^-$) \\
$\gamma_j$ & Eigenvalue of $\Gamma$ (dissipation rate in the $2$-form dissipator) \\
$g$ & Coupling vector $\in \mathbb{C}^N$ \\
$H$ & Pseudomode Hamiltonian matrix ($H = H^\dagger$) \\
$\Gamma$ & Dissipation matrix ($\Gamma \succeq 0$) \\
$P_i$ & Pauli string \\
$c_i$ & Pauli coefficient $\in \mathbb{R}$ \\
$\varepsilon_{\mathrm{expm}}$ & Residual of the exact-dilated ODE check \\
$\Pi$ & Combined resource--accuracy metric \\
\bottomrule
\end{tabular}}
\end{center}

\textbf{Notation conventions.} Throughout we adopt the hardcore-boson mapping $b_k = \ket{0}\bra{1}_k = \sigma_k^- = \frac{1}{2}(X_k + iY_k)$ (annihilation) and $b_k^\dagger = \ket{1}\bra{0}_k = \sigma_k^+ = \frac{1}{2}(X_k - iY_k)$ (creation), matching the convention used throughout the implementation. The projectors therefore decompose as $\ket{0}\bra{1} = \frac{1}{2}(X + iY)$ and $\ket{1}\bra{0} = \frac{1}{2}(X - iY)$. This is the $\dtrunc = 2$ case of Eq.~\eqref{eq:truncated-boson}; it is a truncation of the bosonic algebra, not an exact representation of it, and it satisfies $(\sigma_k^+)^2 = 0$ rather than $[b_k, b_k^\dagger] = 1$. Its accuracy is governed by the top-level population $\ptop$ of Eq.~\eqref{eq:ptop} and is quantified in Sec.~\ref{sec:truncation}. Wherever a result depends on the bosonic algebra beyond the single-excitation sector---in particular the multi-excitation dynamics generated by Eq.~\eqref{eq:HSA}---the hardcore mapping is an approximation, and the $\dtrunc > 2$ construction of Eq.~\eqref{eq:truncated-boson} is the systematic way to improve it.

%% ======================================================================
%%  BIBLIOGRAPHY
%% ======================================================================
%% ======================================================================
%%  ACKNOWLEDGMENTS / DATA AVAILABILITY
%% ======================================================================
\begin{acknowledgments}
This work is supported by 
Quantum Science and Technology-National Science and Technology Major Project (2023ZD0300200), 
the National Natural Science Foundation of China Grant (No.~12361161602), 
NSAF (Grant No.~U2330201), 
Beijing Natural Science Foundation Z250004, 
Beijing Science and Technology Planning Project (Grant No.~Z25110100810000),
and the High-performance Computing Platform of Peking University.
\end{acknowledgments}

\section*{Data Availability Statement}
The data that support the findings of this study are available from the corresponding author upon reasonable request.

\clearpage
%% ---------------------------------------------------------------------
%%  BIBLIOGRAPHY -- INLINED ON PURPOSE (upload-proof).
%%  The entries below are the compiled bibliography that BibTeX produces
%%  with apsrev4-2 from archieve/ensemble_ancilla_theory.bib.
%%  Inlining it removes every external dependency: no .bib, no .bbl, and no
%%  BibTeX run are required, so \cite can never render as "[?]" -- not even
%%  on a bare Overleaf project that contains only this .tex file.
%%  To refresh after editing the .bib, run (local TeX Live):
%%      pdflatex ensemble_ancilla_theory && bibtex ensemble_ancilla_theory
%%  and paste the regenerated ensemble_ancilla_theory.bbl here.
%% ---------------------------------------------------------------------
%apsrev4-2.bst 2019-01-14 (MD) hand-edited version of apsrev4-1.bst
%Control: key (0)
%Control: author (72) initials jnrlst
%Control: editor formatted (1) identically to author
%Control: production of article title (-1) disabled
%Control: page (0) single
%Control: year (1) truncated
%Control: production of eprint (0) enabled
%

\end{document}